\documentclass[runningheads]{llncs}

\usepackage[T1]{fontenc}
\usepackage{graphicx}
\usepackage{amssymb}
\usepackage{amsfonts}
\usepackage{amsmath}
\usepackage{algorithm}
\usepackage{algorithmicx}
\usepackage{algpseudocode}

\renewcommand{\algorithmicrequire}{\textbf{Input:}}
\renewcommand{\algorithmicensure}{\textbf{Output:}}

\begin{document}
\title{Border tracing in oriented adjacency graphs \\ of polygonal tilings\\
(Preprint, July 17, 2025)}
\author{Petra Wiederhold, Tonatiuh Matos-Wiederhold}
\institute{P.W.: Departamento de Control Autom\'atico, Centro de Investigaci\'on y de Estudios Avanzados, \\
Avenida I.P.N. 2508, Col. San Pedro Zacatenco, 07360 M\'exico, CDMX  \\
T.M.W.: Department of Mathematics, University of Toronto, \\
Bahen Centre, 40 St. George Street, Toronto, Ontario, M5S 2E4, Canada\\
\email{petra.wiederhold@cinvestav.mx , pwiederhold@gmail.com , t.wiederhold@mail.utoronto.ca} 
}

\maketitle

\begin{abstract}
The paper presents a border tracing algorithm for sets of polygonal tiles which are identified with the nodes of an oriented adjacency graph. This algorithm is the first one proposed for objects in an arbitrary edge-to-edge tiling of convex polygons equipped with an adjacency relation, although it adapts a known method to determine so-called border meshes of subgraphs of oriented graphs. We employ several adjacencies to study the corresponding border meshes and contours resulting from the algorithm, and compare them to another type of boundary. Special attention is given to border tracing for connected objects in rectangular, triangular or hexagonal tilings, using diverse adjacency based connectivity types. The latter can be useful, for example, to analyse digital images made of square, rectangular, triangular or hexagonal pixels. 
\end{abstract}


\section{Introduction and review of previous work}
\label{sec:introduction}

\textit{Border tracing}, also called \textit{boundary tracing}, \textit{boundary following} or \textit{contour following} \cite{VossSuesseBuchBV}, is an important segmentation method for two-dimensional digital image processing which determines the frontiers of objects. Boundary tracing algorithms commonly first are formulated for binary images where the \textit{object points} have a special value in the image, while all other points, called \textit{background} points, have another value. These algorithms later are combined with methods of object detection, such as filtering, edge detection or texture recognition. The boundary of an object is expected to separate the object from the background. The actual meaning of concepts as border, boundary or contour, depends on the model of the discrete plane. 

The elements of the discrete plane $\mathbb{Z}^2$, more generally $(c\mathbb{Z})^2$,  $c\in\mathbb{R}, c>0$, are usually called \textit{grid points} or \textit{pixels}. In the \textit{grid point model}, an irreflexive symmetric relation called \textit{adjacency} or \textit{neighbourhood relation} $A$ is introduced in $(c\mathbb{Z})^2$, then $((c\mathbb{Z})^2,A)$ is a graph, graph theory provides paths and connectivity. For example, the well-known 4- and 8-adjacencies on $(c\mathbb{Z})^2$ provide 4- and 8-paths and 4- or 8-connected objects \cite{KongRosDigTop89,RosenfeldKak1982,WiederholdMorales2009,WiederholdEncyclop2016}. In this model, the border or boundary of an object is a set of special object pixels, and certain sequences of border pixels are called border curves, boundary curves or contours. The pixels in $(c\mathbb{Z})^2$ can be identified with the elements of a square tiling of $\mathbb{R}^2$ where the square tiles have side length $c$, then objects become identified with sets of square tiles. The present paper employs a grid point model of a more general discrete plane where the elements of a discrete set, for example the pixels of a binary digital image, are identified with the tiles of a polygonal tiling. Then objects become modelled as sets of polygonal tiles, and boundaries are special sets of polygons.

Although square pixels constitute the standard model for 2D digital images, its generalization to polygonal tiles is justified by the notable attention that poly\-go\-nal tilings, specially rectangular, triangular and hexagonal tilings, have received for several decades as alternative model of the supports of 2D digital images. For example, the textbook \cite{MarchandBook} employs the three regular plane tilings (of square tiles or equilateral triangles or hexagons) to study geometrical properties of digital objects. General polygonal tilings have been employed, for example, to study the preservation of topological pro\-per\-ties during thinning in \cite{WiederholdMorales2009,Brass1999,Saha2000,Saha2001} and to describe convexity fea\-tures via the minimal perimeter polygon of digital objects in \cite{SklanskyChazHans1972,SklanskyKib1976}. Triangular and hexagonal pixels have been explicitly used, for example, in the following: 

\noindent \textbf{--} to develop tools for image processing \cite{Nagy2017_Morphology,Nagy2018_Dilation,Nagy2018_Tomography} and image modelling \cite{Nagy2024},

\noindent \textbf{--} to design thinning algorithms that preserve topological and geometrical properties of the objects of interest \cite{Kardos2013,Deutsch1972,Kardos2015,Kardos2017,Palagyi2024},

\noindent \textbf{--} to perform geometrical transformations \cite{Her1995,Nagy2018_Rotation,Nagy2020}, to define geometrical figures such as straight lines or circular arcs, and to study shortest paths \cite{Liu1,Liu2,Dutt2024,Nagy2017_DSS,Nagy2017_ChamferPolyg},

\noindent \textbf{--} to design digital distance functions \cite{Luczak1976,Nagy2014} with applications in distance transformations employed for skeletonization \cite{Borgefors1988,Nagy2023}.

\noindent \textbf{--} Special coordinate systems to handle triangular and hexagonal pixels were proposed, for example, in \cite{Nagy2015}.

\noindent \textbf{--} Triangular pixels were suggested for graphical data visualization in \cite{Nagy2022}.

\noindent \textbf{--} Some advantages of hexagonal pixels in comparison to square pixels were discussed both from technical and theoretical points of view in \cite{Turner2007}.  

\noindent \textbf{--} Representations of objects in digital images as unions of polygonal tiles, independently from the ``geometrical form" of the pixels, can be useful in object classification or recognition. For example, in \cite{Aman2023,Biswas2017}, triangular tilings are superimposed on $\mathbb{Z}^2$ to construct triangular covers or maximum sized unions of triangles fitting inside the object.

Boundary tracing for 4- and 8-connected objects in $\mathbb{Z}^2$ is well-known and described, for example, in the widely used textbooks \cite{KletRosDigGeometry2004,GonzalezWoods4,GonzalezBookMatlab3} and the monograph \cite{HermanBook}. It was generalized to $(c\mathbb{Z})^2$ and then for edge-\-connected subsets of rectangular tilings (where the tiles not necessarily are of the same size) in \cite{Wiederhold_JMIV2024}. Boundary tracing algorithms for digital objects of triangular or hexagonal pixels, equivalently, for subsets of triangular or hexagonal tilings, were proposed in the literature only implicitly in general theoretical works such as \cite{SklanskyKib1976,VossOldBuch,VossBuch}, and recently in \cite{Wiederhold_LNCS2024,Wiederhold_DAM2024,Wiederhold_CyS2024} for triangular tilings. 

In \cite{SklanskyKib1976} boundary tracing is used implicitly as preprocessing step for an algorithm to determine the minimal perimeter polygon of so-called normal complexes in acute mosaics, this corresponds to certain type of vertex-connected sets of tiles in edge-to-edge polygonal tilings of the plane, where the union of any two tiles that share a common side forms a convex polygon. 
The assumptions made in \cite{SklanskyKib1976} are satisfied for rectangular and triangular tilings, but generally not for hexagonal tilings. Nevertheless, it was shown in \cite{Wiederhold_CyS2024} that the boundary tracing algorithm from \cite{SklanskyKib1976} is not correct for vertex-connected sets of tiles in triangular tilings. 

In \cite{VossOldBuch,VossBuch} theoretical foundations for digital image modelling based on adjacency graphs, also named adjacency structures, neighbourhood graphs or neighbourhood structures, were developed. This work was much later briefly summarized in Section 4.3 of the widely known textbook \cite{KletRosDigGeometry2004}. 
In \cite{VossOldBuch,VossBuch}, the elements of a discrete set\footnote{For $D\subset \mathbb{R}^n$, $D$ is called a \textit{discrete set} if every point $d\in D$ lies in an open set $U(d)\subset \mathbb{R}^n$, due to the Euclidean topology, such that $U(d)\cap D = \{ d\}$.} 
 $D\subset \mathbb{R}^n$ that may be the support of a digital image, for example  $D=(c\mathbb{Z})^n$, are identified with the nodes of an \textit{adjacency graph} $(D,A)$. The graph edges are given by an irreflexive symmetric binary relation $A$ on $D$ called \textit{adjacency} or \textit{neighbourhood relation}. The known 4- and 8-adjacencies on $\mathbb{Z}^2$ and the 6- , 18- and 26-adjacencies on $\mathbb{Z}^3$ are examples of such relations \cite{KletRosDigGeometry2004}. The adjacency $A$ generates paths and connectivity. In \cite{VossOldBuch,VossBuch} the graph $(D,A)$ is enriched by a so-called \textit{orientation} which gives rise to a set of directed paths, including so-called \textit{border meshes} for subgraphs, and a generic algorithm to find such border meshes was proposed. 
 
The present paper adapts the ``Border Mesh Determination" method from \cite{VossBuch} to develop a general Border Tracing Algorithm for objects in polygonal tilings represented by oriented adjacency graphs. We study properties of the resulting \textit{border meshes}, specially of the \textit{contour} defined for connected objects without holes, under the edge- and vertex-adjacencies. We prove that then, for certain orientations, the so-called contour circumscribes the whole object (Theorem \ref{thm:Alg-finds-contour}) and that the contour separates an edge-connected connected object from the background (Theorem \ref{thm:planar-graph-contour-separates}). It is worth to note that a contour is a special closed path of object tiles but generally is not a digital Jordan curve.
We also analyse the contour in comparison to a boundary that relates the object being a set of tiles to the union of these polygons in the plane $\mathbb{R}^2$. We discuss numerous examples applying our algorithm to objects in rectangular, triangular and hexagonal tilings employing diverse adjacency relations and including objects with holes. Our algorithm and studies are particularly useful for objects in digital binary images made of rectangular, triangular or hexagonal pixels.

This work continues and generalizes previous investigations from \cite{Wiederhold_LNCS2024,Wiederhold_DAM2024} where boundary tracing was used as a preprocessing step to determine the minimal perimeter polygon for edge-connected sets of triangular tiles, and from \cite{Wiederhold_CyS2024} that studied some properties of the contours of edge- and vertex-connected sets of triangular tiles.

In the remaining, Section \ref{sect:oriented-graph} introduces to oriented graphs and reviews meshes and the Border Mesh Determination algorithm from \cite{VossOldBuch,VossBuch}. This is applied in Section \ref{sect:oriented-adj-graph-tiling} to oriented adjacency graphs of polygonal tilings. Section \ref{sect:border-trace-polyg-tiling} presents our Border Tracing Algorithm. Section \ref{sect:contour-boundary} studies properties of border meshes, defines contours and compare them  to a boundary related to the Euclidean plane where the digital objects are embedded; it contains Theorem \ref{thm:Alg-finds-contour} whose proof is presented in the Appendix. Section \ref{sect:contour-planar-adj-graph} deals with border meshes and contours for polygonal tilings with planar adjacency graphs, it includes Theorem \ref{thm:planar-graph-contour-separates}. Sections \ref{sect:contour-rectangular-non-planar} and \ref{sect:contour-triangular-non-planar} consider border meshes in rectangular and triangular tilings, including non-planar adjacency graphs. Some conclusions complete the paper.

\section{Oriented graphs}
\label{sect:oriented-graph}

Recall that a graph $G=(V,E)$ is constituted by a non-empty set $V$ of nodes and a set $E$ of edges given as an irreflexive symmetric binary relation on $V$, $G$ is called finite if $V$ is finite. For $p\in V$, the nodes related to $p$ are also named \textit{\textbf{neighbours}} of $p$. We suppose that for each node $p$, the number of neighbours of $p$ is finite, it is named the \textit{\textbf{valence}} of $p$ and denoted by $v(p)$. Any subset $S\subset V$ induces a subgraph of $G$ by restricting the relation $E$ on $S\times S$.

A \textbf{\textit{path}}
\footnote{There is a difference between the concepts of path in Graph Theory and in Digital Geometry. For the latter case, a path is defined as any sequence of nodes or points, for example, in the textbooks \cite{RosenfeldKak1982} (p. 206), \cite{PavlidisBook1982} (p. 134), \cite{KletteZamperoni1996} (p. 385). Our path notation is due to \cite{Rosenfeld1970Connectivity,AlexanderThaler1971} and the modern textbook \cite{KletRosDigGeometry2004} (p. 127).}
 of length $n$ in $G$ is a sequence of nodes $(p_0, p_1, p_2, \cdots , p_n)$ such that for each $i=0, 1, 2, \cdots , n-1$, $(p_i,p_{i+1})\in E$. It is called a \textit{\textbf{closed path}} if also $p_0 = p_n$. A single point forms a (closed) path of length $0$. A closed path is a \textit{\textbf{simple path}} or a \textit{\textbf{cycle}} if each of its nodes has exactly two neighbours in this path. 

Paths generate connectivity: a set $S\subset V$ is called \textbf{\textit{connected}} if for any two nodes $p,q\in S$, there is a path $(p= p_0, p_1, p_2, \cdots , p_n =q)$ in $S$. A subset $C\subset S$ is a \textit{\textbf{component}} of $S$ if it is a maximal connected subset of $S$, i.e., $C$ is connected and for any $p\in (S\setminus C)$, $C\cup\{ p\}$ is not connected. Clearly a connected set coincides with its unique component. A single point $p$ that has no neighbour in $S$, forms a component $\{ p\}$. If $S$ has at least two nodes, $p\in S$ is an \textit{\textbf{end node}} of $S$ if $p$ has exactly one neighbour in $S$. 

$G=(V,E)$ is a \textit{\textbf{planar graph}} if it has a \textit{\textbf{planar representation}} in the plane $\mathbb{R}^2$ where the nodes are drawn as points and the elements of $E$ as line or curve segments in such a way that these curves do not intersect each other in points distinct from the points that represent the nodes. If a finite planar graph $G$ has cycles, its planar representation generates two-dimensional regions in $\mathbb{R}^2$ called \textit{\textbf{faces}} or \textit{areas} which are circumscribed by all shortest cycles. Then there is a finite number $a$ of faces where $(a-1)$ faces are bounded, and one face is unbounded, informally said, it is the complement of the union of all bounded faces. 

\begin{definition} (from \cite{VossBuch}) For each node $p\in V$ in a graph $G=(V,E)$, let a cyclic sequence $z(p)= (q_1, q_2, \cdots ,q_{v(p)})$ represent an order of all neighbours of $p$. The set $Z= \{ z(p): p\in V\}$ of all these cyclic orders is called an \textbf{orientation} of $G$ and $(V,E,Z)$ is named an \textbf{oriented graph}.
\label{def:oriented-graph}
\end{definition}

In the following we consider the (unordered) pair $(p,q)\in E$ also in the sense that then both directed edges (i.e., ordered pairs) $(p,q)$ and $(q,p)$ belong to the graph. Note that the appearance of $t$ just before $r$ in $z(s)$ in Definition \ref{def:predecessor-directed-edge} can always be made visible via a shifting of $z(s)$, which is a cyclic sequence due to Definition \ref{def:oriented-graph}.

\begin{definition} (from \cite{VossBuch}) Let $(V,E,Z)$ be an oriented graph. For distinct $t,s,r\in V$ and the directed graph edges $(t,s)$ and $(s,r)$, $(t,s)$ is defined as \textbf{predecessor} of $(s,r)$ if $z(s)= (\cdots , t, r, \cdots  )$, then $(s,r)$ is called \textbf{successor} of $(t,s)$.
\label{def:predecessor-directed-edge}
\end{definition}

\begin{figure}
\centering
\includegraphics[height=3.2cm]{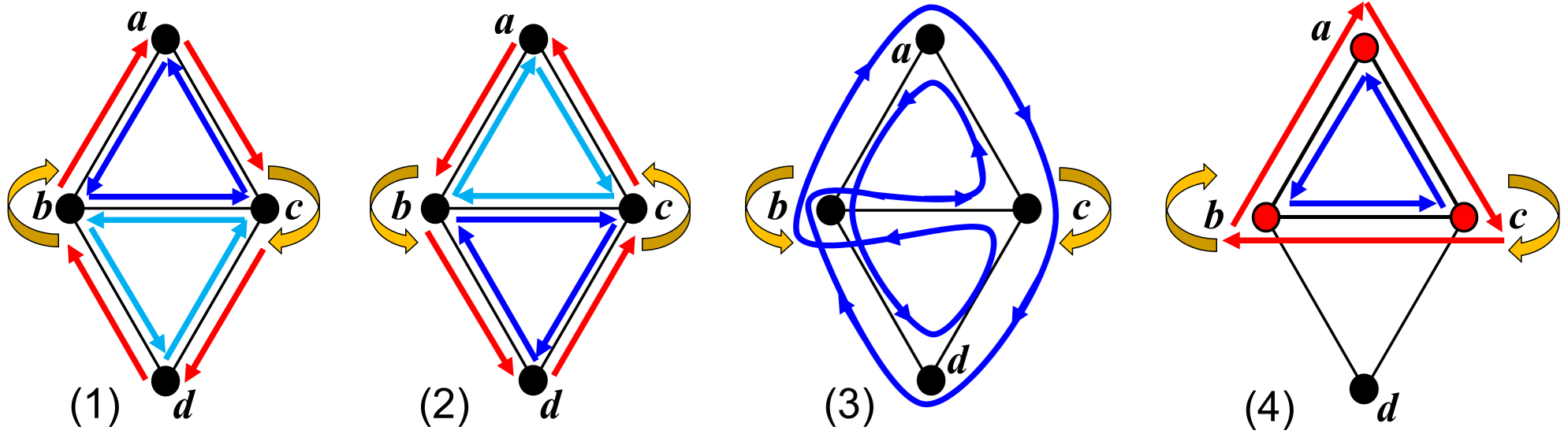}
\caption{A graph $G=(V,E)$ with $V=\{ a,b,c,d\}$, the elements of $E$ are drawn as black lines, $G$ has $n=4$ nodes and $e=5$ edges. Since $a$ and $d$ each has only two neighbours, $z(a)= z(d) = (b,c)$ are their unique possible cyclic orders. $G$ is oriented by $z(b) =(a,c,d)$ and $z(c)= (a,d,b)$ in part (1), but by $z(b) =(a,d,c)$ and $z(c)= (a,b,d)$ in (2). Both orientations generate two meshes of length 3 and one mesh of length 4, these three meshes circumscribe the faces (including the unbounded face ``outside") formed by the planar graph $G$. The number $m$ of meshes coincides with the number of faces, and the Euler equation $n-e+m = 2$ holds. The orientation in (3) is given by $z(b) =(a,d,c)$ and $z(c)= (a,d,b)$, it generates a mesh that traces each edge of the graph $G$ in both directions, hence $m=1$ and $n-e+m = 0\neq 2$. In (4), $G$ is oriented as in (1) and a proper subgraph $G'= (S,E_S)$ is given by $S= \{ a,b,c\}$, these nodes are drawn in red. Restricting the orientation to the nodes of $S$, two meshes illustrated by blue and red arrows are obtained. The blue mesh also belongs to the oriented graph $G$ shown in (1), but the mesh drawn in red in (4) is a border mesh due to Definition \ref{def:border-mesh} since it does not belong to $G$.}
\label{fig:small-graph-orientations}
\end{figure}

As developed in \cite{VossBuch}, using the predecessor relation, each directed edge (i.e., ordered pair) of nodes in $(V,E,Z)$ generates a (possibly infinite) sequence of directed graph edges which is called a \textbf{\textit{mesh}} (or a cycle in \cite{KletRosDigGeometry2004}). As a result, an oriented graph naturally has a set $M$ of meshes, we can write $(V, E, Z, M)$. Every mesh is uniquely generated by each of its participating directed graph edges. At least two distinct nodes are necessary to generate a mesh. A mesh also can be seen as the path of nodes belonging to the participating graph edges. As Figure \ref{fig:small-graph-orientations} shows, a mesh may pass through the same node several times, and each directed graph edge $(t,s)$, equally its reversed directed edge $(s,t)$, is traced by some mesh. 

\begin{figure}
\centering
\includegraphics[height=3.7cm]{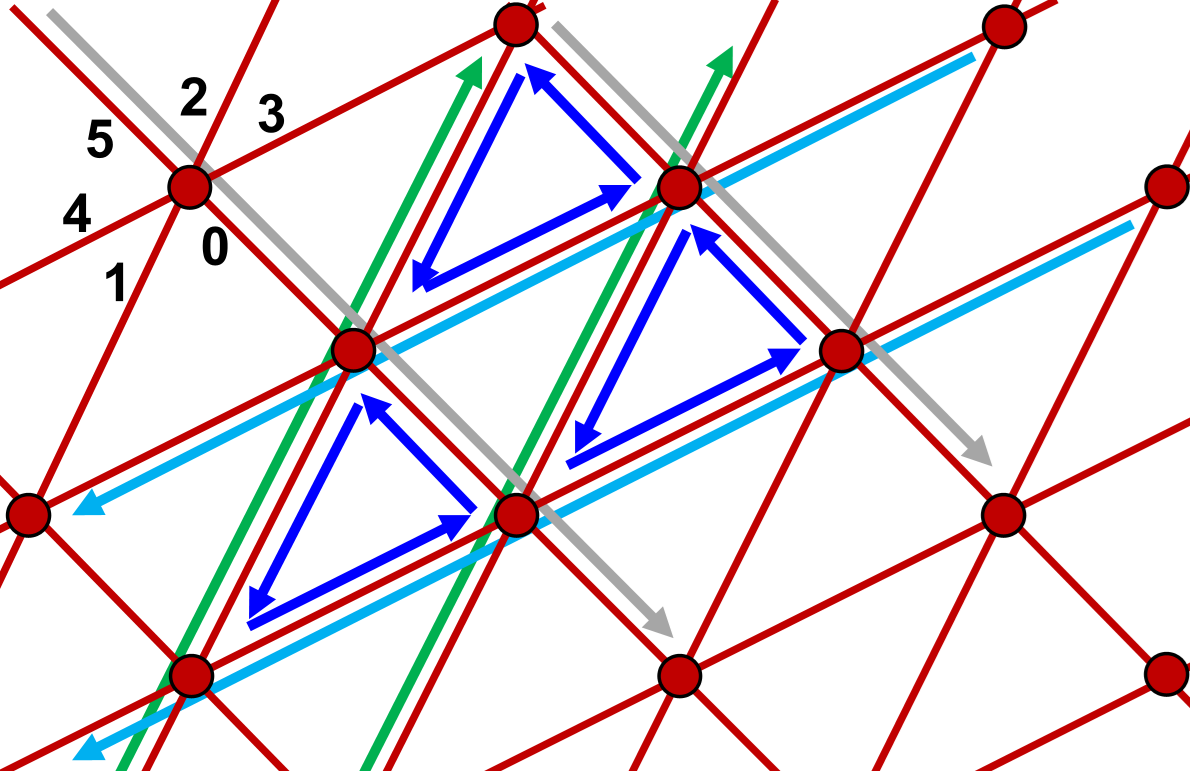}
\hskip0.3cm
\includegraphics[height=3.7cm]{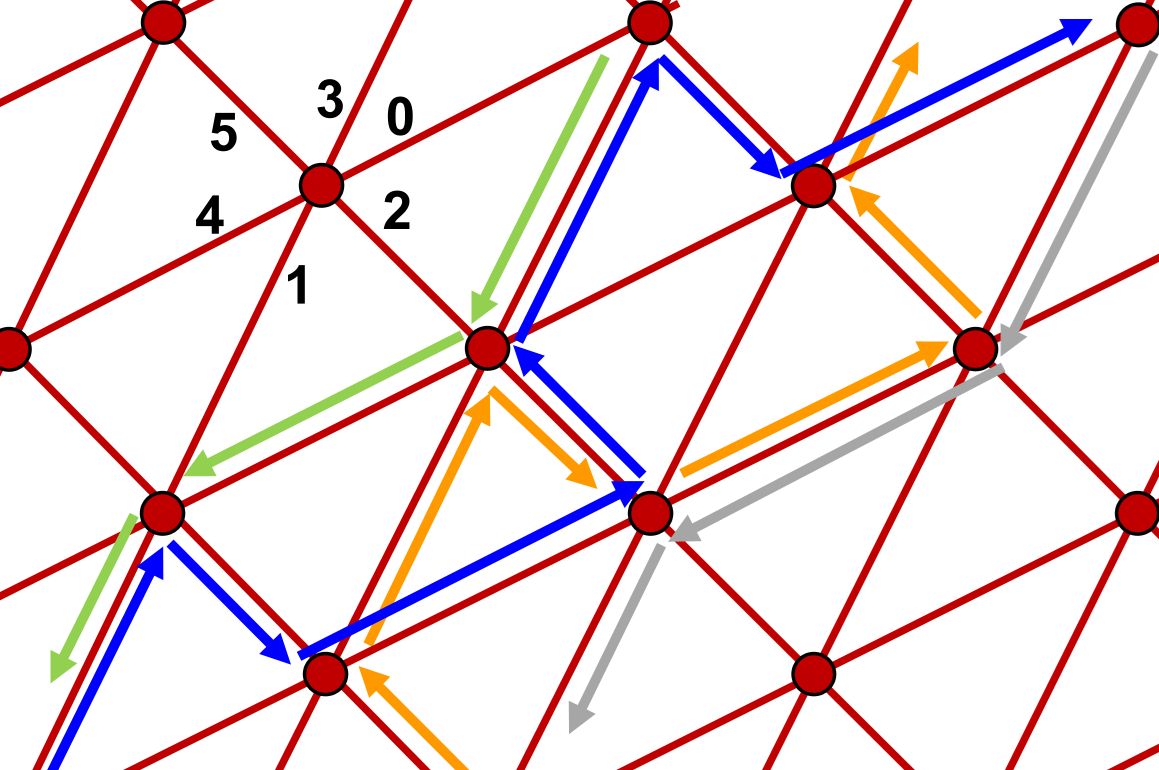}
\caption{The vertices and sides of the triangles of a tiling provide the nodes and edges of this graph, each node has six neighbours, the smallest graph cycles circumscribe the triangles. In each figure, let the six neighbours of any node $p$ be ordered in a cyclic sequence $z(p) = (q_0, q_1, \cdots , q_5)$ where the index $i$ of $q_i$ corresponds to the number used to label the edge $(p,q_i)$ in the figure. This generates an orientation of the graph due to Definition \ref{def:oriented-graph}. In the left figure, the meshes of length 3 drawn in dark blue correspond to the shortest graph cycles, three other types of meshes (drawn in light blue, green and grey) are not cyclic, they are infinite sequences of directed edges. In the right figure, the orientation only generates non-cyclic meshes which are infinite sequences of directed edges, illustrated by several colours.}
\label{fig:triang-grid-orientations}
\end{figure}

Figures \ref{fig:small-graph-orientations} and \ref{fig:triang-grid-orientations} show examples of oriented graphs. The nodes and edges of the infinite graphs in Figure \ref{fig:triang-grid-orientations} are, respectively, the vertices and sides of all polygons belonging to a tiling. Such a tiling is a set of polygons whose union covers the plane, and where the intersection of any two polygons $P_1, P_2$ is empty, or is a common vertex of at least three polygons, or is a straight line segment being a full side of $P_1$ and of $P_2$ \cite{Gruenbaum}. In Section \ref{sect:oriented-adj-graph-tiling} we will consider another type of graphs generated from tilings.

\begin{figure}
\centering
\includegraphics[height=3.8cm]{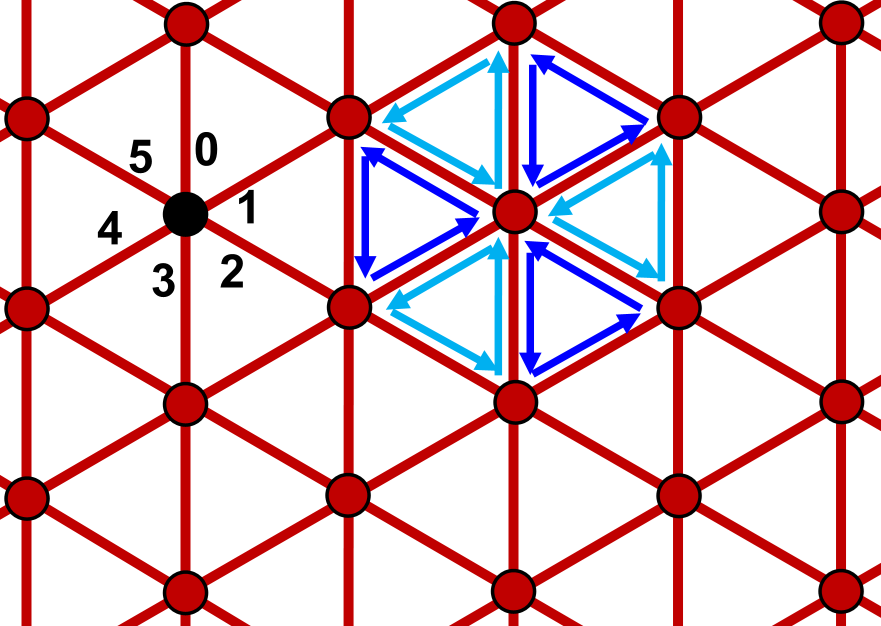}
\hskip0.2cm
\includegraphics[height=3.8cm]{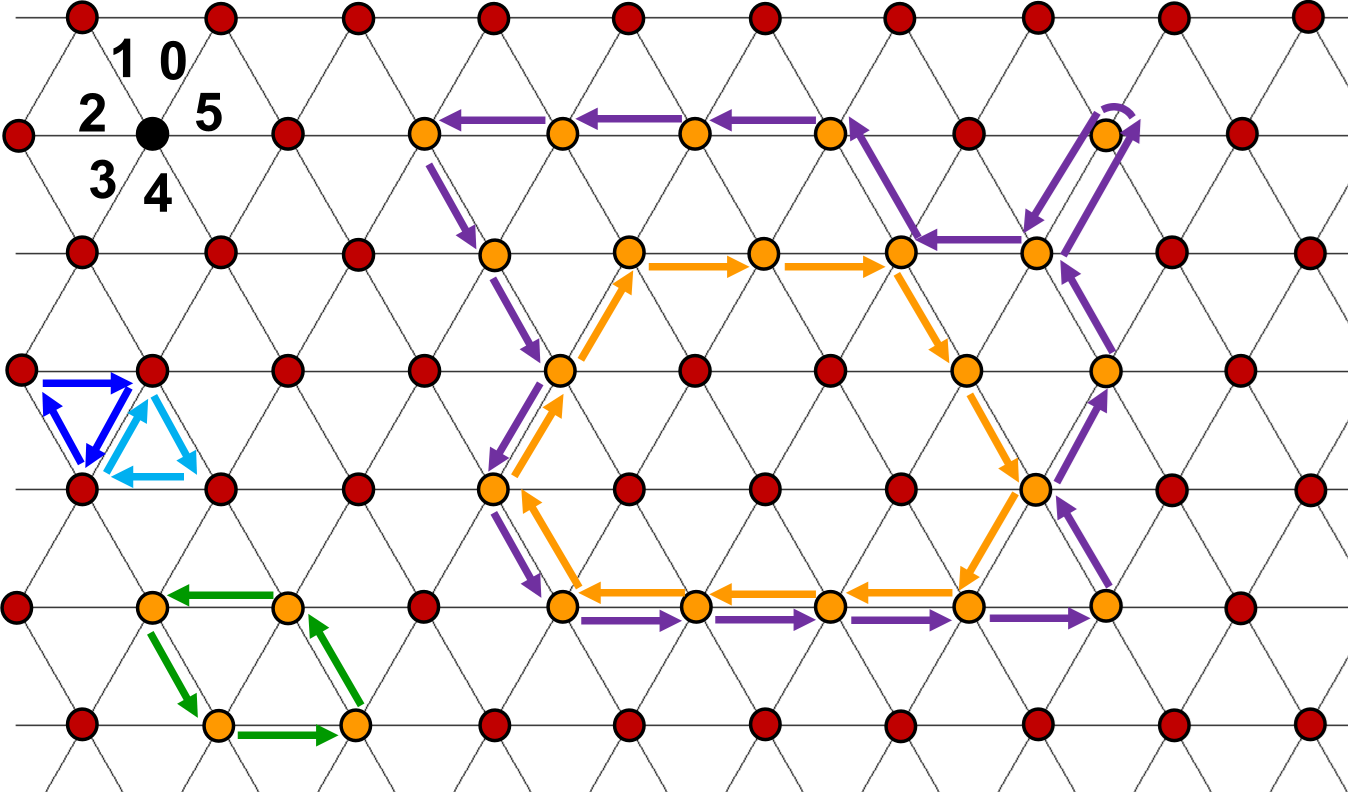}
\caption{In each of the two graphs, every node $p$ has six neighbours cyclically ordered due to the numbers labelling the edges starting from $p$. This defines an orientation that generate meshes of length 3 (drawn by blue arrows) that correspond to all smallest triangular cycles. In the right figure, the set $S$ of nodes drawn in orange induces a subgraph $G'$ of $G$ which is not connected and ``has a hole". Although $G'$ contains many meshes of length 3 that also belong to $G$, the restriction of all cyclic orders to neighbours lying in $S$ generates three new meshes illustrated by purple, green and orange arrows, which are border meshes of $S$ due to Definition \ref{def:border-mesh}.}
\label{fig:triang-grid-border-mesh}
\end{figure}

\begin{figure}
\centering
\includegraphics[height=3.4cm]{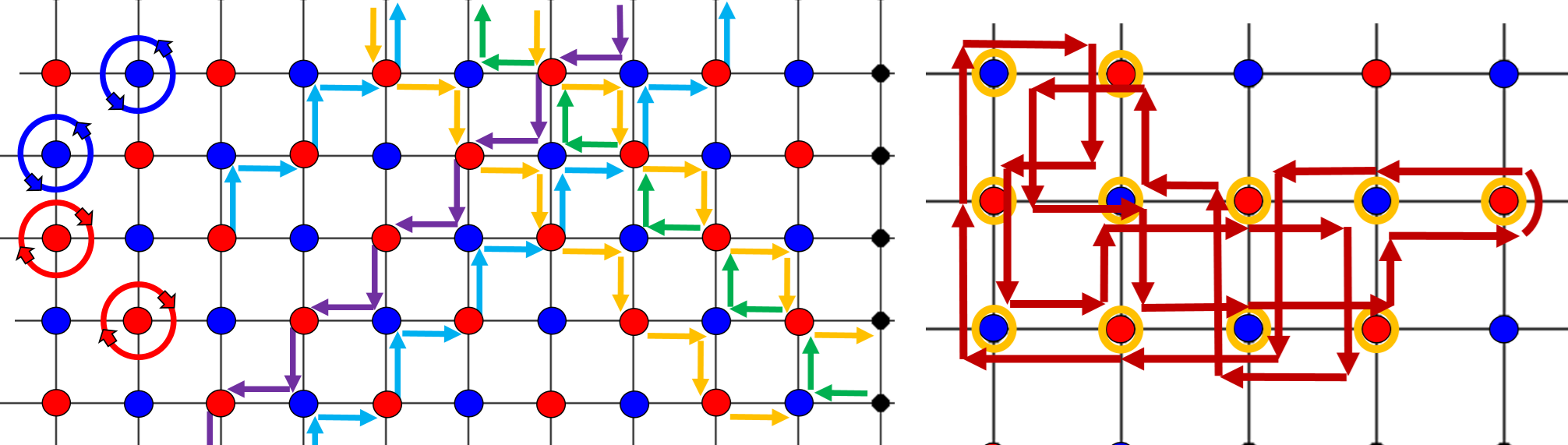}
\caption{In this square grid graph $G$, the four neighbours of each blue node are cyclically ordered in counterclockwise sense, whereas the four neighbours of each red node are ordered in clockwise sense. This defines an orientation that generate four types (drawn by different colours) of meshes all being of infinite length. In the right figure, the set $S$ of nodes highlighted by orange circles induces a subgraph $S$ that has a unique mesh, drawn using brown arrows, which is a border mesh of $S$ due to Definition \ref{def:border-mesh}.}
\label{fig:square-grid-example-border-mesh}
\end{figure}

If $G=(V,E,Z,M)$ is an oriented graph and $S$ is a proper subset of $V$ then $S$ generates an induced subgraph by restricting $E$ on $S\times S$, but also $Z$ can be restricted by con\-strai\-ning each cyclic order $z(p)$ of $p\in S$ to contain only the neighbours of $p$ that belong to $S$. In consequence, $S$ induces an \textbf{\textit{oriented adjacency subgraph}} $G'= (S, E_S, Z_S, M_S)$. For $S\neq V$, there exists $p\in S$ whose cyclic order $z'(p)$ in $G'$ is distinct from $z(p)$ in $G$. This causes the occurrence of new meshes in the subgraph, that is, $M_S\neq M$, as can be observed in Figures \ref{fig:small-graph-orientations}, \ref{fig:triang-grid-border-mesh} and \ref{fig:square-grid-example-border-mesh}.

\begin{definition} Let $G=(V,E,Z,M)$ be an oriented graph and $S$ be a proper subset of $V$. Any mesh of the induced subgraph $G'= (S, E_S, Z_S, M_S)$ that does not belong to $M$, is called a \textbf{border mesh} of $S$ (in $G$).
\label{def:border-mesh}
\end{definition}

A generic algorithm called \textbf{``Border Mesh Determination"} to determine a border mesh of any finite proper subset $S\subset V$ in an oriented graph $G=(V,E,Z,M)$ was proposed in the books \cite{VossOldBuch,VossBuch} by Voss, it is applicable to any connected oriented graph, in particular regardless of whether it is planar or not \cite{KletRosDigGeometry2004}. The algorithm starts finding a first directed edge $(p_0,p_1)$ that belongs to a border mesh of $S$, it is given by $p_0, p_1\in S$ such that $(p_0,p_1)\in E$ and $p=p_0$ has a neighbour $q\in (V\setminus S)$. Then $q$ belongs to $z(p)$ in the orientation $Z$ of $G$ but not to the restricted sequence $z'(p)\in Z_S$ in $G'$. Therefore, if $z(p) = (q_1,q_2,\cdots , q_{v(p)})$, $q=q_i$ for some $i\in\{ 1,2,\cdots , v(p)\}$, using the index \textit{mod} $(v(p)-1)$; if $q_{i+1}\in S$ then $p_1= q_{i+1}$ has been found. If $q_{i+1}\in (V\setminus S)$, the algorithm continues inspecting $q_{i+2}, q_{i+3}, \cdots $, the first found node belonging to $S$ is taken as $p_1$. For each last found node $p_k$, $k\geq 1$, considering $z(p_k) = (r_1, r_2, \cdots , r_{v(p_k)})$, $p_{k-1}=r_j$ for some $j\in\{ 1,2,\cdots , v(p_k)\}$. Examining $r_{j+1}, r_{j+2}, r_{j+3}, \cdots $, the first found node that belongs to $S$ is taken as $p_{k+1}$. The algorithm stops when it finds $p_{k+1}=p_0$, again. It is affirmed in \cite{VossOldBuch,VossBuch} that then a border mesh given as the cyclic sequence of directed edges $((p_0, p_1), (p_1, p_2), \cdots , (p_{n-1}, p_n))$ and as the closed path $(p_0, p_1, p_2, \cdots , p_n)$ in $S$ was determined. 
The Border Mesh Determination due to Voss is briefly reported in other textbooks: in Section 3.1.3 of \cite{KletteConcise2014}, and in Section 4.3.4 of \cite{KletRosDigGeometry2004} where some ideas of border marking are suggested to determine all border meshes of $S$.

\begin{figure}
\centering
\includegraphics[height=3.4cm]{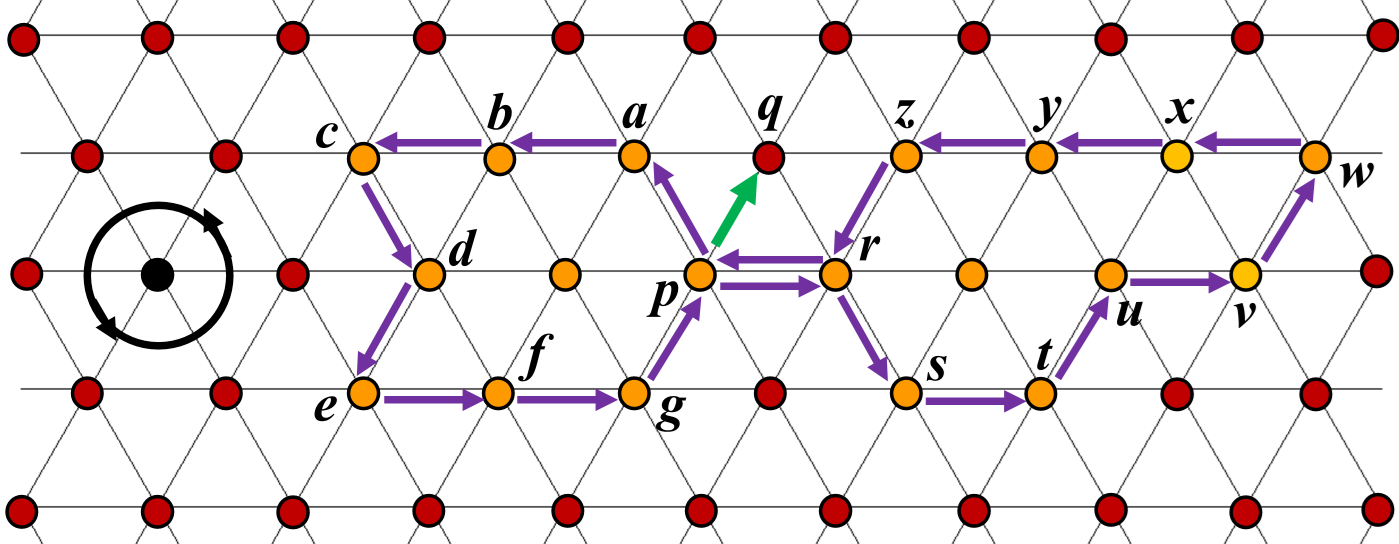}
\caption{The nodes of an object $S$ are drawn in orange, other nodes in brown, the graph edges by thin black lines. The cyclic order of the neighbours for each node is due to the counterclockwise order of the edges starting at that node. Suppose that the Border Determination Algorithm from \cite{VossBuch} begins with $p\in S$ and $q\not\in S$, to find the border mesh passing through $p_0=p$, $p_1=a$, and then $b, c, d, e, f, g$. The next found node is $p_{k+1}=p_0$, the algorithm stops which is erroneous since the border mesh continues, it is given by the cyclic sequence of nodes $(p, a, b, c, d, e, f, g, p, r, s, t, u, v, w, x, y, z)$. Note that in a graph where $p_0$ has large valence, a border mesh could pass several times through $p_0$ before having been completely traced.}
\label{fig:example-boundTracVoss-wrong}
\end{figure}

It is easy to see that border meshes of distinct components of $S$ are disjoint. 
The Border Mesh Determination algorithm from \cite{VossOldBuch,VossBuch} finds a border mesh of a component of $S$ that has at least two nodes and is surrounded by nodes from $(V\setminus S)$. It does not investigate with care the ending condition. Figure \ref{fig:example-boundTracVoss-wrong} shows that, in general, it is not sufficient to reach again the first node to stop the mesh determination. The reason is that a mesh is uniquely determined by any of the directed edges involved but not just by a node. To correct the error, when 
reaching again the first node, $p_{k+1}=p_0$, the algorithm should determine the next node $p_{k+2}$. Only if $p_{k+2} =p_2$, the border mesh was traced completely. Otherwise, the algorithm should continue. This correction will be included in our algorithms in Section \ref{sect:border-trace-polyg-tiling}.

\begin{figure}
\centering
\includegraphics[height=3cm]{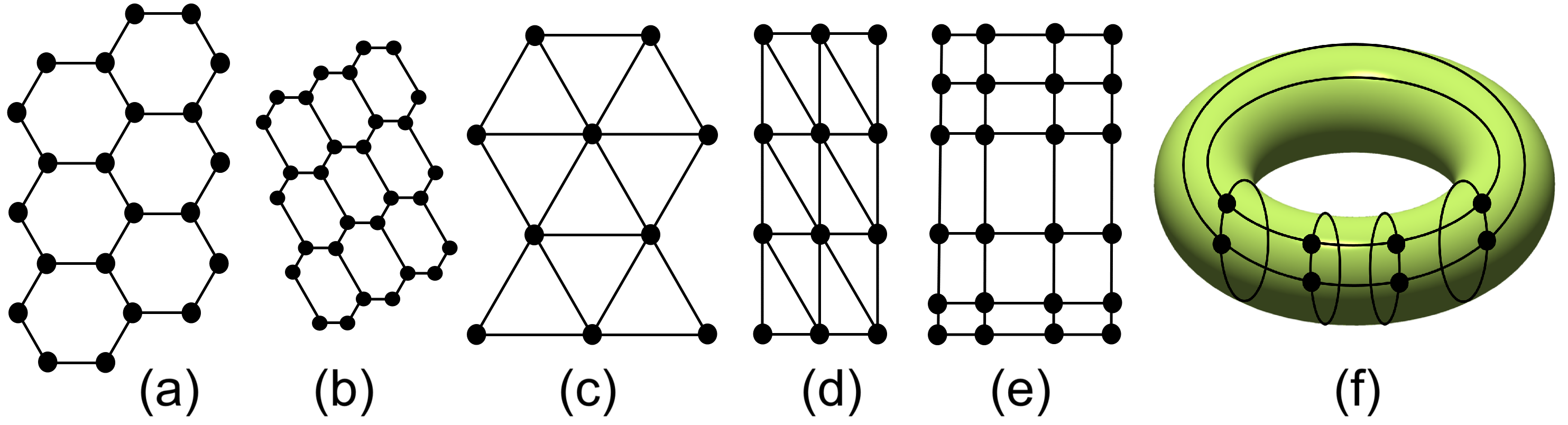}
\caption{Small parts of the graphs $G$ proposed in \cite{VossBuch} to model the support of a 2D digital image. In (a) and (b), each node has $v=3$ neighbours and each mesh has length $l=6$, $(v,l)=(6,3)$ in (c) and (d), $(v,l)=(4,4)$ in (e). In (f), a graph $G$ with $(v,l)=(4,4)$ and $n=8$ nodes is shown as embedded on a torus.}
\label{fig:Voss-solutions}
\end{figure}
 
As a result of the theory developed in \cite{VossOldBuch,VossBuch}, a discrete set being the support of a two-dimensional digital image is suggested to be modelled by a finite planar adjacency graph $G'$ which is a subgraph of a larger finite so-called toroidal structure $G$ that can be seen as isomorphic to a graph embedded on a torus. The planarity of $G'$ is required to ensure a separation property of border meshes; they separate objects from the background. Imposing that in $G$, all nodes have the same valence $v$ and all meshes the same length $l$, where $G$ is doted by the counterclockwise or the clockwise orientation, a system of equations lead to the solutions for $G$ given as $(v,l)\in \{ (3,6), (4,4), (6,3)\}$. The ``hexagonal graph" with $(v,l)=(3,6)$ has $m\in \mathbb{N}$ meshes, $n=2m$ nodes and $e=3m$ edges, $(v,l)=(4,4)$ represents a ``rectangular graph" with $n\in \mathbb{N}$ nodes, $m=n$ meshes and $e=2m$ edges, and $(v,l)=(6,3)$ a ``triangular graph" with $n\in \mathbb{N}$ nodes, $m=2n$ meshes and $e=3n$ edges, see Figure \ref{fig:Voss-solutions}. Depending on the orientation of $G$, the meshes clockwise or counterclockwise circumscribe the faces of the graph. The theory in \cite{VossOldBuch,VossBuch} finally excludes non-planar adjacency graphs, for example, the 8-adjacency on $\mathbb{Z}^2$, although it is widely used in practice.

\section{Oriented adjacency graphs of polygonal tilings} 
\label{sect:oriented-adj-graph-tiling}

Whereas the oriented graphs in Section \ref{sect:oriented-graph} are abstract structures, we consider now graphs whose nodes are polygons belonging to tilings of the plane $\mathbb{R}^2$.

For this, recall that a \textit{curve} may be defined as a set $\gamma =f([0,1])\subset\mathbb{R}^2$ where $f:[0,1]\subset\mathbb{R} \rightarrow\mathbb{R}^2$ is a continues function; $\gamma$ is a \textit{closed curve} if $f(0)= f(1)$. A closed curve $\gamma $ is called \textit{simple} or a \textit{\textbf{Jordan curve}} if $f$ is injective on $[0,1)$; then $\gamma$ does not touch itself excepting that its starting and ending points coincide. A Jordan curve has a well-defined interior $Int(\gamma)$ being a bounded open region enclosed by $\gamma$ and an unbounded exterior $\mathbb{R}^2\setminus (Int(\gamma)\cup \gamma )$. 
We consider $\gamma$ a \textbf{\textit{polygonal curve}} if it is closed and a concatenation of finitely many straight line segments, i.e., there are $n\in\mathbb{N}$ and $s_0$, $s_1$, $s_2,\cdots ,s_n$ with $s_0=0< s_1< \cdots <s_n=1$ such that for every $i\in\{ 1,2,\cdots ,n\}$, $f([s_{i-1},s_i])$ is a straight line segment. In this paper we are also interested in polygonal curves that are \textit{\textbf{weakly simple curves}}, such a curve may touch itself in several points, but never transversely crosses itself. 

Both simple and weakly simple curves can be traced in counterclockwise or clockwise sense. Once fixed the tracing sense, a polygonal curve $\gamma $ can be uniquely represented by the finite cyclic ordered sequence of its vertices $(v_1, v_2, v_3, \cdots ,v_n)$. For this, a point $v_i\in \gamma $ is a \textit{vertex} of $\gamma $ if the straight line segment $\overline{v_{i-1}v_{i+1}}$ (with index \textit{mod} $n$) does not lie in $\gamma $. Note that there are other representations of $\gamma $, which are not unique, by point sequences that include more curve points besides the vertices. 

A \textbf{\textit{simple polygon}} is a compact set $P\subset\mathbb{R}^2$ whose frontier $fr(P)$ is a polygonal Jordan curve, then $P$ is connected, two-dimensional and has no hole. Once fixed the tracing sense (clockwise or counterclockwise), the curve $fr(P)$ can be uniquely represented by the finite cyclic ordered sequence of its vertices, for example, by $(v_1, v_2, v_3, \cdots ,v_n)$. Each vertex of the curve $fr(P)$ is also called a vertex of the polygon $P$. Remember that a set $M\subset \mathbb{R}^2$ is \textit{convex} if for every $p,q\in M$, the straight line segment $\overline{p,q}$ lies in $M$.

By a \textit{\textbf{polygonal tiling}} $\mathcal{T}$ we mean a countable set of simple convex polygons named \textit{\textbf{tiles}}, whose union covers the plane, and where the intersection of any two distinct tiles, either is empty, or is a common side of both tiles, called an \textit{\textbf{edge}} of the tiling, or is a point which is a common vertex of at least three tiles. Since the polygons in $\mathcal{T}$ are bounded sets but their union covers the plane, $\mathcal{T}$ is an infinite set. Nevertheless, we suppose that $\mathcal{T}$ is locally finite, that is, any point $x\in\mathbb{R}^2$ is contained in an open ball which intersects only a finite number of tiles. This implies that any tile of $\mathcal{T}$ intersects only a finite number of other tiles. Then $\mathcal{T}$ is an edge-to-edge polygonal tiling due to \cite{Gruenbaum} and a mosaic due to \cite{SklanskyKib1976}. 
 
Now let $\mathcal{T}$ be a polygonal tiling. Then $\mathcal{T}$ is called a \textbf{\textit{rectangular tiling}} if all tiles are rectangles, which may be of different sizes. In this paper, $\mathcal{T}$ is considered a \textbf{\textit{triangular tiling}}, respectively, a \textbf{\textit{hexagonal tiling}}, if all tiles are triangles, respectively, convex hexagons, that are congruent to each other.

Any irreflexive symmetric binary relation $A$ on $\mathcal{T}$ generates a graph $(\mathcal{T},A)$. Since the motivation of identifying a discrete set with a polygonal tiling includes the idea of introducing connectivity, the graph $(\mathcal{T},A)$ corresponding to the whole tiling which covers the (connected) plane $\mathbb{R}^2$ should be connected, and, a path should correspond to a set of tiles whose union forms a connected set in $\mathbb{R}^2$. This justifies our limited notion of adjacency relation as follows:

\begin{definition} Let $\mathcal{T}$ be a polygonal tiling. An irreflexive symmetric binary relation $A$ on $\mathcal{T}$ is called an \textbf{adjacency} or \textbf{neighbourhood relation} on $\mathcal{T}$ if it satisfies the following: 

\noindent (i) if $(t_1, t_2)\in A$ then the tiles $t_1, t_2$ intersect each other, 

\noindent (ii) the graph $(\mathcal{T},A)$ is connected.

\noindent (iii) Any finite set $\mathcal{C}\subset \mathcal{T}$ has only one infinite complementary component, i.e., there is only one infinite $A$-connected component of $(\mathcal{T}\setminus \mathcal{C})$.

\noindent If $(t_1, t_2)\in A$, $t_1, t_2$ are named \textbf{($A$-) adjacent} or \textbf{($A$-)neighbours}, $t_1$ is a neighbour of $t_2$ and $(\mathcal{T},A)$ an \textbf{adjacency graph}. 
If all tiles $t\in \mathcal{T}$ have the same valence $k= v(t)$, $A$ is called a \textbf{\textit{k-adjacency}}, then we have \textbf{\textit{k-neighbours}} and a \textbf{\textit{k-adjacency graph}}.
\label{def:polyg-adjacency}
\end{definition}

\begin{figure}
\centering
\includegraphics[height=2.8cm]{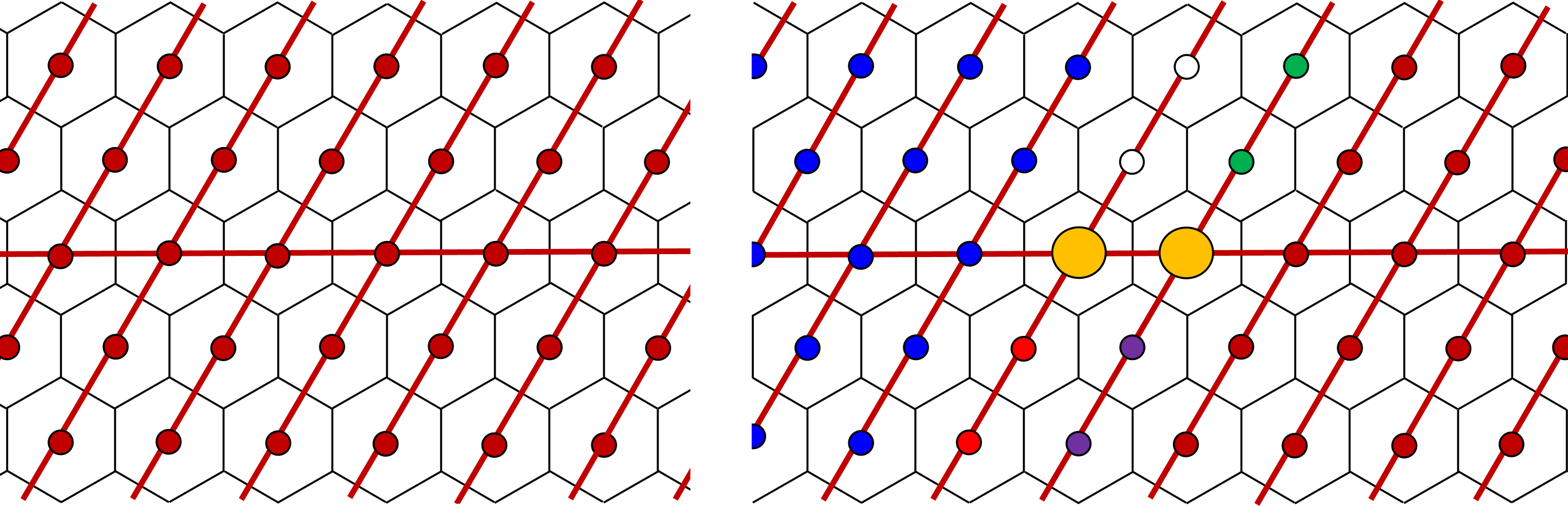}
\caption{In this adjacency on a hexagonal tiling, each node has two neighbours except those of the middle row that have valence 4, this row makes the graph connected. In the right figure, the finite set of the two nodes shown as big yellow dots, has six infinite complementary components drawn in different colours.}
\label{fig:forbidden-adjacacency}
\end{figure}

A condition similar to (iii) was also imposed in \cite{KletRosDigGeometry2004}. Clearly the complement $(\mathcal{T}\setminus \mathcal{C})$ is infinite for any finite set of tiles $\mathcal{C}$, since $\mathcal{T}$ is infinite. Due to the condition (ii), one expects that a unique $A$-component of $(\mathcal{T}\setminus \mathcal{C})$ surrounds the set $\mathcal{C}$. But some adjacencies satisfy conditions (i) and (ii) and also that each tile has finitely many neighbours but do not fulfil condition (iii), as the example of Figure \ref{fig:forbidden-adjacacency} shows, such adjacencies are excluded from the present work.

Due to our assumptions on a polygonal tiling, any two tiles that intersect each other, share a side or a vertex. This motivates the following special adjacencies:

\begin{definition} Let $\mathcal{T}$ be a polygonal tiling and $t_1, t_2\in \mathcal{T}$ two distinct tiles. 

\noindent \textbf{--} $t_1, t_2\in \mathcal{T}$ are called \textbf{edge- ad\-ja\-cent} or \textbf{edge-neigh\-bours} if they share a common side. 

\noindent \textbf{--} $t_1, t_2\in \mathcal{T}$ are called \textbf{vertex- ad\-ja\-cent}  or \textbf{vertex-neigh\-bours} if they intersect each other, that is, they have a common vertex. 

\label{def:polyg-edge-vertex-neighbours}
\end{definition}

\begin{figure}
\centering
\includegraphics[height=2.8cm]{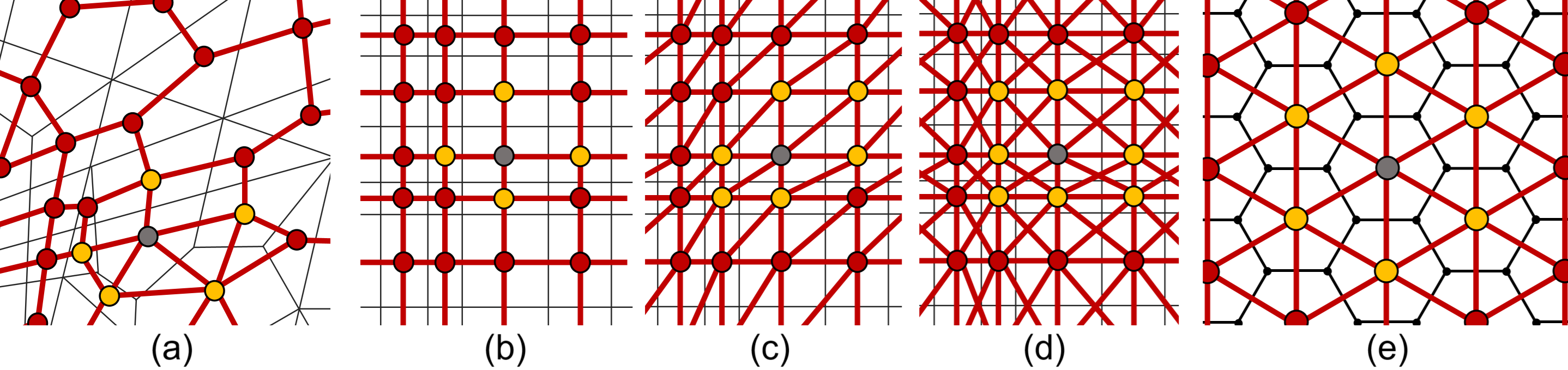}
\caption{Adjacency graphs of polygonal tilings, the polygons provide the nodes drawn as dots, the graph edges are depicted as brown line segments. In each graph, a node is highlighted in grey and its neighbours in beige. (a),(b),(e) show edge-adjacency graphs. The adjacency on a rectangular tiling in (c) considers all edge-neighbours but also two vertex-neighbours, then each node has valence 6. The vertex-adjacency for rectangular tiles presented in (d) generalises the 8-adjacency that is well-known for square tiles. Note that for the tiling in (e), two nodes are edge-neighbours if and only if they are vertex-neighbours.}
\label{fig:polyg-adjac-graphs-1}
\end{figure}

\begin{figure}
\centering
\includegraphics[height=2.9cm]{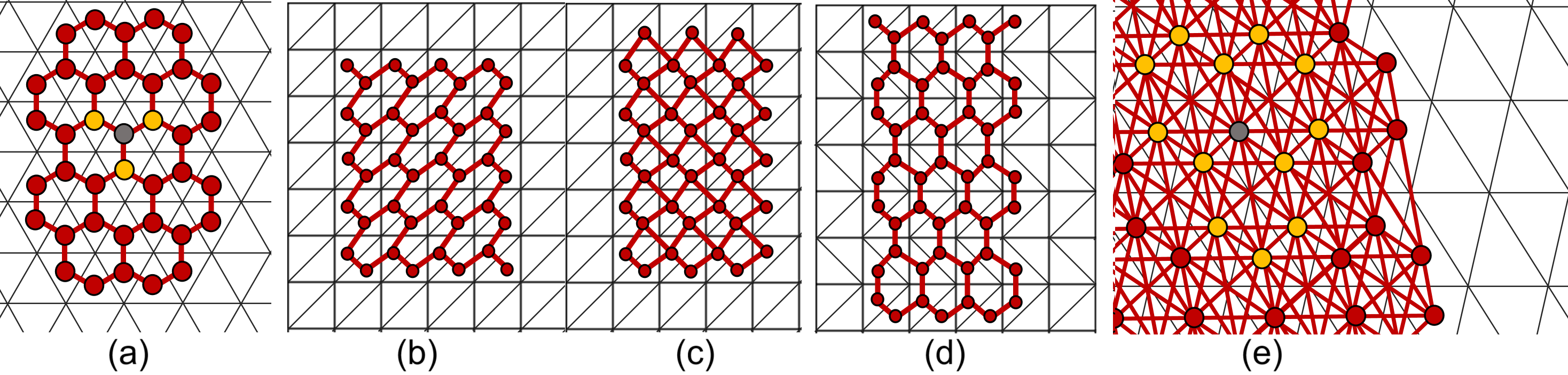}
\caption{For some triangular tilings, (a),(b),(d) show parts of the edge-adjacency graphs. The 4-adjacency graph in (c) results by adding to the graph of (b) one vertex-neighbour for each node. For another tiling, a part of the vertex-adjacency graph is shown in (e), a node is drawn in grey and its neighbours in beige.}
\label{fig:polyg-adjac-graphs-2}
\end{figure}

\begin{figure}
\centering
\includegraphics[height=3cm]{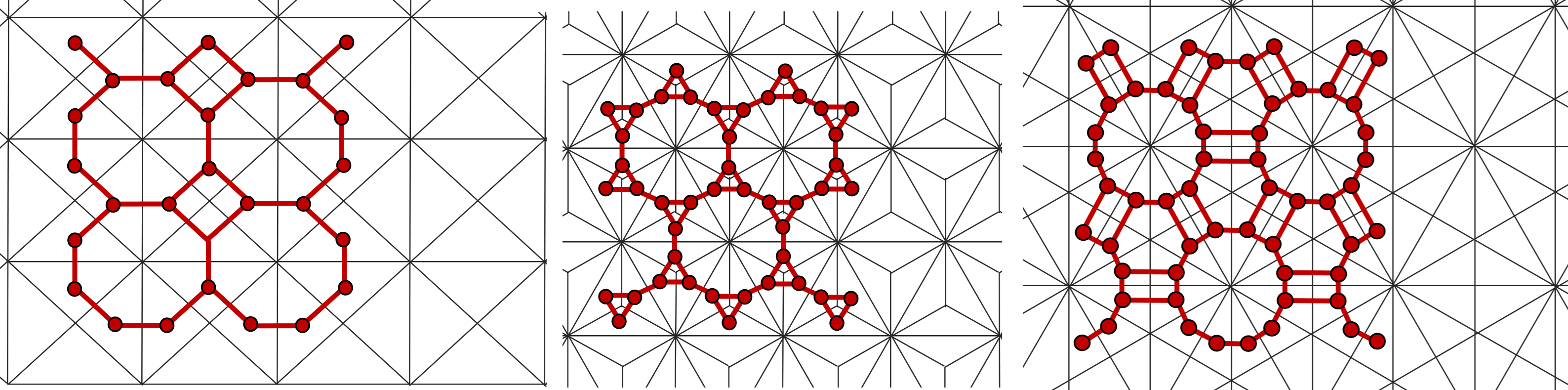}
\caption{Parts of the edge-adjacency graphs of triangular tilings, where the smallest graph cycles are not hexagons but have diverse lengths.}
\label{fig:polyg-adjac-graphs-3}
\end{figure}

If $A$ is the edge-adjacency, we use the concepts of \textit{edge-path} and \textit{edge-connected} set, similarly, we consider \textit{vertex-paths} and \textit{vertex-connected} sets. Clearly edge-neigh\-bours also are vertex-neigh\-bours but generally not vice versa. Due to Definition \ref{def:polyg-adjacency}, any adjacency on $\mathcal{T}$ is contained in the vertex-adjacency. Since by the local finiteness of $\mathcal{T}$ any tile $t$ intersects only a finite number of other tiles, $t$ has only finitely many neighbours for any adjacency. 
Figures \ref{fig:polyg-adjac-graphs-1}, \ref{fig:polyg-adjac-graphs-2} and
\ref{fig:polyg-adjac-graphs-3} show examples of adjacency graphs of polygonal tilings, some of them are planar and others are not. 
Note that a tile that is a polygon with $k$ sides, has $k$ edge-neighbours. Not every adjacency on $\mathcal{T}$ includes the edge-adjacency; for example, an adjacency on a hexagonal tiling could admit only some of the edge-neighbours of each tile. 

In the adjacency graph $(\mathcal{T},A)$, paths are sequences of tiles. If $\mathcal{T}$ is a square tiling, the edge- and vertex-adjacencies correspond, respectively, to the 4- and 8-adjacencies on $(c\mathbb{Z})^2$; simple edge- and vertex-paths represent the well-known Jordan digital curves or simple 4- and 8-curves \cite{KletRosDigGeometry2004,GonzalezWoods4,GonzalezBookMatlab3}. For triangular tilings, $k=3$ for the edge-adjacency, see Figures \ref{fig:polyg-adjac-graphs-2} and \ref{fig:polyg-adjac-graphs-3}. Some triangular tilings, such as that of Figure \ref{fig:polyg-adjac-graphs-2}(e), satisfy $k=12$ for the vertex-adjacency. 

By Definition \ref{def:polyg-adjacency}, any finite set of tiles $\mathcal{C}$ has exactly one infinite complementary component. Eventually, $(\mathcal{T}\setminus\mathcal{C})$ also has finite components, which gives rise to the following definition of a hole due to \cite{KletRosDigGeometry2004}.

\begin{definition}
We call any non-empty finite subset $\mathcal{C}$ of a polygonal tiling $\mathcal{T}$ a \textbf{(digital) object}. For an object $\mathcal{C}$ in an adjacency graph 
$(\mathcal{T}, A)$, each finite component of $(\mathcal{T}\setminus\mathcal{C})$ is named a \textbf{hole} or an \textbf{$A$-hole} of $\mathcal{C}$.
\label{def:object-hole}
\end{definition}

An object is called a complex in \cite{SklanskyChazHans1972,SklanskyKib1976}. Any object $\mathcal{C}\subset \mathcal{T}$ induces a subgraph of $(\mathcal{T}, A)$, restricting the relation $A$ on $\mathcal{C}\times \mathcal{C}$. The complement $(\mathcal{T}\setminus\mathcal{C})$ is also named the \textbf{\textit{background}} of $\mathcal{C}$. 
Denote the point set union of an object by 
$|\mathcal{C}| = \bigcup \mathcal{C} = \{ p\in\mathbb{R}^2: p\in t\  \hbox{for a tile}\  t\in \mathcal{C}\}$. While $\mathcal{C}$ is a set of tiles, $|\mathcal{C}|$ is a subset of $\mathbb{R}^2$. 

Connectivity, components and holes are determined by $A$. If $A$ is a $k$-adjacency, a hole of $\mathcal{C}$ also is called a \textbf{\textit{k-hole}}. An important property of a hole $\mathcal{H}$ of an object $\mathcal{C}$ is that any path from some $t\in\mathcal{H}$ to some tile of the infinite component $\mathcal{D}$ of $(\mathcal{T}\setminus\mathcal{C})$ must contain an object tile, i.e., no path can escape from the hole to $\mathcal{D}$ without intersecting the object. That $\mathcal{C}$ has no hole is equivalent to that the background $(\mathcal{T}\setminus \mathcal{C})$ is $A$-connected.

\begin{lemma}
If $A$ is an adjacency on a polygonal tiling $\mathcal{T}$ which contains the edge-adjacency and $\mathcal{C}\subset \mathcal{T}$ an object, then any $A$-hole of $\mathcal{C}$ is a union of edge-holes of $\mathcal{C}$. 
\label{lemma:holes}
\end{lemma}

\begin{proof}
Let $t$ be an arbitrary tile of an $A$-hole $\mathcal{H}$ of $\mathcal{C}$, denote by $\mathcal{D}$ the infinite component of $(\mathcal{T}\setminus \mathcal{C})$. By the hypothesis, edge-neighbours in $\mathcal{T}$ also are $A$-neighbours. Hence any edge-path $w$ from $t$ to some tile of $\mathcal{D}$ also is an $A$-path and then contains an object tile. In consequence $t$ belongs to some edge-hole of $\mathcal{C}$.
\end{proof}

Applying Definition \ref{def:oriented-graph}, an adjacency graph $(\mathcal{T},A)$ can be enriched by an orientation $Z= \{ z(t): t\in \mathcal{T}\}$ of cyclic orders of the neighbours of all tiles. One obtains an \textbf{\textit{oriented adjacency graph}} $G=(\mathcal{T}, A, Z, M)$ which naturally has a set $M$ of meshes generated by the predecessor relation between directed graph edges from Definition \ref{def:predecessor-directed-edge}. An object $\mathcal{C}$ is finite and hence a proper subset of $\mathcal{T}$, it generates an oriented adjacency subgraph $G'=(\mathcal{C}, A_{\mathcal{C}}, Z_{\mathcal{C}}, M_{\mathcal{C}})$ and a non-empty set of border meshes of $\mathcal{C}$. 

\begin{definition}
Suppose that the adjacency graph $G=(\mathcal{T}, A)$ of a polygonal tiling $\mathcal{T}$ is represented in the plane $\mathbb{R}^2$ such that each node is drawn as the centre point of the corresponding tile and each graph edge as a straight line segment joining neighbouring tiles. If the order of the neighbours $q_1, q_2, \cdots , q_{v(t)}$ in $z(t)$ of every tile $t\in \mathcal{T}$ is due to the counterclockwise order of the graph edges incident with $t$ (i.e., connecting $t$ with its neighbours), $Z=\{ z(t): t\in \mathcal{T}\}$ is called the \textbf{\textit{counterclockwise orientation}} for $G$. Analogously, the \textbf{\textit{clockwise orientation}} for $G$ is defined.
\label{def:counter-clock-orientations}
\end{definition}

The special orientations for $G$ due to Definition \ref{def:counter-clock-orientations} have the correct intuitive meaning only for the prefixed representation of $G$ in $\mathbb{R}^2$. The counterclockwise orientation is used in Figures \ref{fig:triang-grid-border-mesh}(right part) and \ref{fig:example-boundTracVoss-wrong}, Figure \ref{fig:triang-grid-border-mesh}(left part) applies the clockwise orientation.
In these examples, the counterclockwise (resp. clockwise) orientation of a planar graph $G=(\mathcal{T}, A)$ generates meshes that circumscribe all the faces of $G$ in clockwise (resp. counterclockwise) sense.

\section{Border tracing in oriented adjacency graphs of polygonal tilings}
\label{sect:border-trace-polyg-tiling}

\begin{figure}
\centering
\includegraphics[height=3cm]{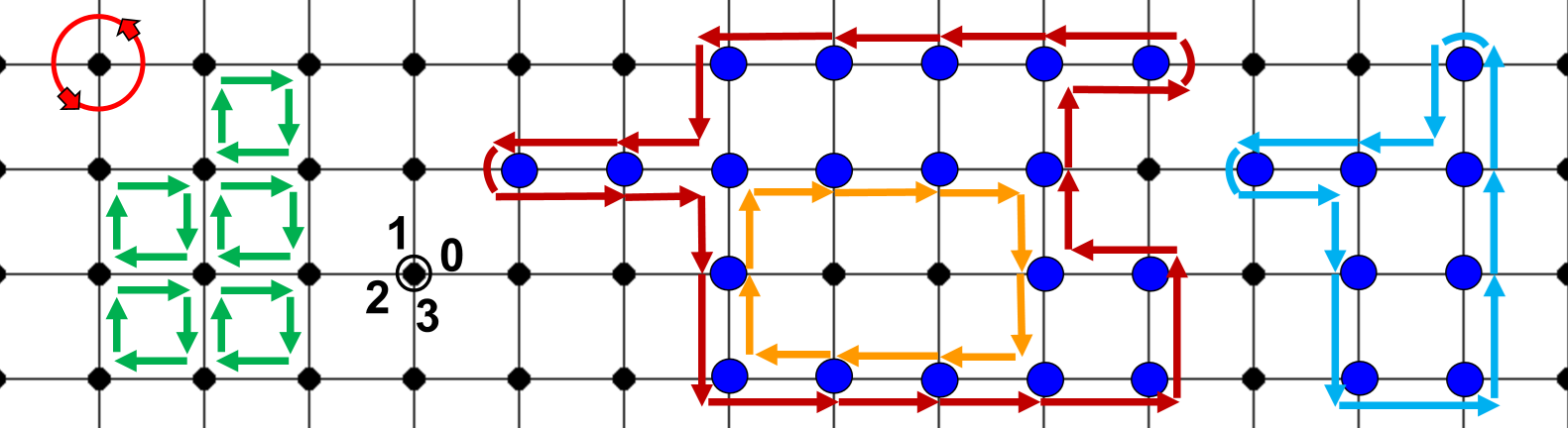}
\caption{The nodes of the 4-adjacency graph $G$ of a square tiling are drawn as dots, the graph edges as black straight line segments, the underlying tiling is not shown. The counterclockwise order of the neighbours around each node gives an orientation that produces meshes of length 4 which circumscribe all the graph faces, illustrated by green arrows. All meshes of $G$ are of this form. The nodes drawn as big blue dots form an object $\mathcal{C}$ that has two components and a hole. The restricted orientation of the subgraph induced by $\mathcal{C}$ generates three border meshes of $\mathcal{C}$ which are depicted using blue, brown and orange arrows.}
\label{fig:border-mesh-SquareEx3}
\end{figure}

Let $G=(\mathcal{T}, A, Z, M)$ be an oriented adjacency graph of a polygonal tiling $\mathcal{T}$, with the edge set $A$, an orientation $Z$ and the set $M$ of meshes generated by $Z$. Due to Definition \ref{def:polyg-adjacency}, $G$ is connected. As seen in Section \ref{sect:oriented-graph}, any proper subset $\mathcal{C}$ of $\mathcal{T}$, specially an object, induces an oriented subgraph $G' = (\mathcal{C}, A_{\mathcal{C}}, Z_{\mathcal{C}}, M_{\mathcal{C}})$ by appropriate restriction of $A$ and $Z$, resulting in $M_{\mathcal{C}}\neq M$, each mesh $m\in (M_{\mathcal{C}}\setminus M)$ is a border mesh of $\mathcal{C}$. Figure \ref{fig:border-mesh-SquareEx3} shows an example of border meshes. 

Our Algorithm \ref{alg:bound-tracing-for-z(p)} adapts the ``Border Mesh Determination" (Algorithm 2.2-1) from \cite{VossBuch}, which briefly is reported as Algorithm 4.3 in \cite{KletRosDigGeometry2004}, to $G=(\mathcal{T}, A, Z, M)$ and an object $\mathcal{C}\subset\mathcal{T}$, but includes our correction on the ending decision mentioned in Section \ref{sect:oriented-adj-graph-tiling}. In order to detect a first object tile, Algorithm \ref{alg:bound-tracing-for-z(p)} requires a finite subset $\mathcal{N}$ of $\mathcal{T}$ that contains and surrounds the object. That is, $\mathcal{N}$ is supposed to satisfy that $\mathcal{C}\subset\mathcal{N}$ and for each tile $t\in\mathcal{C}$, all (including non-object) neighbours of $t$ belong to $\mathcal{N}$. 

Algorithm \ref{alg:bound-tracing-for-z(p)} starts finding a tile $t=t_0\in \mathcal{C}$ that has a neighbour $q\in (\mathcal{N}\setminus \mathcal{C})$. Then $q$ is located in the cyclic sequence $z(t)$, and the tiles that follow $q$ in $z(t)$ are examined one by one whether they belong to $\mathcal{C}$ or not. The first found object tile is taken as $t_1$, to complete the directed edge $(t_0, t_1)$ which uniquely determines the border mesh. Similarly, for each last found tile $t_k$, ``looking back", $t_{k-1}$ is located in $z(t_k)$, then the algorithm inspects whether the tiles that are subsequent to $t_{k-1}$ in $z(t_k)$ belong to $\mathcal{C}$ or not, the first found object tile is taken as $t_{k+1}$, to be added to the list of tiles forming the border mesh. If $t_{k+1}= t_0$, depending on the result of the ``End Condition Test", the algorithm continues if $t_{k+2}\neq t_1$, but stops if $t_{k+2}= t_1$ to return the complete border mesh list, which is denoted by \textit{Cont} because border meshes are called contours in many literature sources. 

The ``End Condition Test" is needed if the border mesh repeats the starting tile $t_0$, as was shown in Section \ref{sect:oriented-graph} by an example. For the particular case that the border mesh of the object $\mathcal{C}$ is a simple path in the adjacency graph $(\mathcal{T}, A)$, which in special contexts has been called a digital Jordan curve \cite{KletRosDigGeometry2004}, this path does not intersect itself, hence the "End Condition Test" is not necessary. In this case, Lines 6-10 could be simply substituted by the unique instruction ``STOP, the algorithm returns the current list \textit{Cont}", then Algorithm \ref{alg:bound-tracing-for-z(p)} would be a faithful adaptation of the algorithm from \cite{VossBuch} to an oriented adjacency graph of a polygonal tiling.

\begin{algorithm}
\begin{algorithmic}[1]

\Require Object $\mathcal{C}\subset \mathcal{T}$, a finite set $\mathcal{N}$ with $\mathcal{C}\subset \mathcal{N}\subset \mathcal{T}$ that surrounds the object, the cyclic order $z(t)\in Z$ for each $t\in\mathcal{N}$.

\Ensure Ordered list \textit{Cont} of tiles forming a border mesh of $\mathcal{C}$ in $G$.

\hrule
\Statex

\State \textbf{Step 1:} By appropriate scanning of $\mathcal{N}$, find a tile $t=t_0\in \mathcal{C}$ that has a neighbour $q\in (\mathcal{N}\setminus \mathcal{C})$. Initialize the list \textit{Cont}$=(t_0)$.

\State \textbf{Step 2:} Locate the tile $q$ in $z(t) = (q_1,q_2,\cdots , q_{v(t)})$. If $q=q_i$, $i\in\{ 1,2,\cdots , v(t)\}$, using the index $\mod (v(t)-1)$, inspect whether the tiles $q_{i+1}, q_{i+2}, q_{i+3}, \cdots , q_{i+v(t)}$ belong to $\mathcal{C}$ or not.
If $q_{i+1}, q_{i+2}, q_{i+3}, \cdots , q_{i+v(t)}$ all belong to $(\mathcal{N}\setminus \mathcal{C})$, STOP the algorithm returning the error message ``$\mathcal{C}$ consists of an isolated tile, it has no border mesh." Otherwise, if $q_j$ is the first tile found belonging to $\mathcal{C}$, set $t_1=q_j$, update the list \textit{Cont} to become \textit{Cont}$=(t_0, t_1)$.

\State \textbf{Step 3:} For the current list \textit{Cont}$=(t_0,$ $t_1,$ $t_2, \cdots ,$ $t_n)$, locate the tile $t_{n-1}$ in $z(t_n) = (q_1,q_2,\cdots , q_{v(t_n)})$. If $t_{n-1}=q_i$, $i\in\{ 1,2,\cdots , v(t_n)\}$, using the index $\mod (v(t_n)-1)$, examine whether the tiles $q_{i+1}, q_{i+2}, q_{i+3}, \cdots , q_{i+v(t_n)}$ belong to $\mathcal{C}$ or not. If $q_j$ is the first tile found belonging to $\mathcal{C}$, set $t'=q_j$, then proceed to the End Condition Test. 
 
\State \textbf{End Condition Test:}

\If {$t'\neq t_0$} add $\, t'$ to the list \textit{Cont}, then go to Step 3.

\Else $\, $ (now $t'= t_0$) add $\, t'$ to the list \textit{Cont}. Then run Step 3 with the current list \textit{Cont} only to obtain a new next tile $\, t'\in\mathcal{C}$. Then,

\If {$t'=t_1$} remove the last tile from the list \textit{Cont}, then STOP.

\Else $\, $ add $\, t'$ to the list \textit{Cont}, then go to Step 3.

\EndIf
\EndIf
\end{algorithmic}
\caption{Border Tracing Algorithm for an object $\mathcal{C}$ in a polygonal tiling $\mathcal{T}$ represented by an oriented adjacency graph $G=(\mathcal{T}, A, Z, M)$.}
\label{alg:bound-tracing-for-z(p)}
\end{algorithm}

\begin{lemma}
For any object $\mathcal{C}$ whose each component has at least two tiles, in a po\-ly\-go\-nal tiling $\mathcal{T}$ represented as an oriented adjacency graph $G=(\mathcal{T}, A, Z, M)$, Algorithm \ref{alg:bound-tracing-for-z(p)} determines a border mesh of $\mathcal{C}$ in $G$ which is uniquely defined by the directed edge $(t_0,t_1)$ found in Steps 1 and 2.
\label{lemma:border-mesh-alg}
\end{lemma}

The latter lemma is clear from the definitions of connectivity and border meshes. It is worth to emphasize that Algorithm \ref{alg:bound-tracing-for-z(p)} can be applied to any oriented adjacency graph $G=(\mathcal{T}, A, Z, M)$ of a polygonal tiling $\mathcal{T}$ and any object $\mathcal{C}\subset\mathcal{T}$ whose each component has at least two tiles. In particular, $G$ may be planar or not, the tiles may be polygons of different types and sizes, each $t\in \mathcal{T}$ may have its individual number $v(t)$ of neighbours which are ordered in $z(t)$. The border mesh found depends on $G$, particularly on its orientation, on the object, and sometimes on the starting tiles $t_0$ and $q$ used in Step 1. If $\mathcal{C}$ consists of an isolated tile, no border mesh is found, Algorithm \ref{alg:bound-tracing-for-z(p)} returns an error message. If $\mathcal{C}$ is not connected, since border meshes of distinct components are disjoint,  Algorithm \ref{alg:bound-tracing-for-z(p)} finds a border mesh of some component of $\mathcal{C}$. If $\mathcal{C}$ has holes, depending on the orientation of $G$ and starting with appropriate tiles $t_0, q$, Algorithm \ref{alg:bound-tracing-for-z(p)} can find the border meshes that circumscribe the holes.  

Evidently, Algorithm \ref{alg:bound-tracing-for-z(p)} has linear time complexity depending of the number of tiles in the border mesh represented by the list \textit{Cont}. In Step 3, for each tile $t_n$ in \textit{Cont}, its neighbours $q_1,q_2,\cdots , q_{v(t_n)}$ are compared with $t_{n-1}$ which requires at most $v(t_n)$ tests. Once determined that $t_{n-1}=q_i$, the tiles $q_{i+1}, q_{i+2}, q_{i+3}, \cdots , q_{i+v(t_n)}$ are inspected whether they belong to $\mathcal{C}$, the number of these inspections is at most $v(t_n)$ since they end finding the first object tile $q_j$. The extreme case $q_j= q_{i+v(t_n)}$ occurs if $t_n$ is an end tile of $\mathcal{C}$, then $t_{n+1} = t_{n-1}$. Note that if $\mathcal{C}$ is not a ``thin" object whose tiles all belong to \textit{Cont}, the algorithm examines only a part of the object.

A graph $(\mathcal{T}, A, Z)$ that is convenient for most applications of digital image analysis, satisfies that the tiles of $\mathcal{T}$ are polygons all of the same type, or of a few types, and, that all tiles of the same type have the same valence, and the data of their neighbours (such as their coordinates) can be computed by similar formulae. Under such homogeneity conditions, the Border Tracing Algorithm can be expressed more efficiently by using a numeric codification of the movement directions from each tile $t$ to its neighbours, instead of employing the individual cyclic sequences $z(t)$ for all nodes $t$. 

\begin{figure}
\centering
\includegraphics[height=2cm]{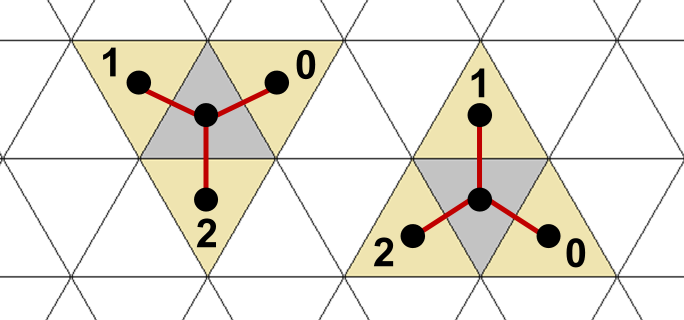}
\hskip0.1cm
\includegraphics[height=2.4cm]{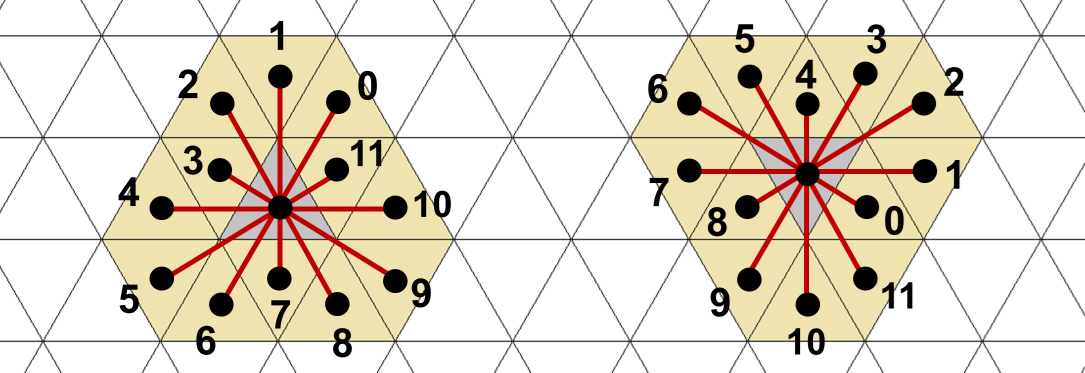}
\caption{Freeman codes for the edge- and vertex-neighbours in the standard triangular tiling providing the counterclockwise orientation.}
\label{fig:Freeman-3-12-triangular}
\end{figure}

To this end, for adjacent tiles $t,t'\in \mathcal{T}$ and $z(t)= (q_1, q_2, \cdots , q_{v(t)})$, $t'=q_i$ for some $i\in\{ 1, 2, \cdots , v(t)\}$, let us define the \textit{\textbf{Freeman code}} of the ordered pair $(t,t')$ to be the number $f(t,t')= i-1$. Then $z(t)$ is represented by a cyclic sequence of numbers $(0, 1, 2, \cdots , v(t)-1)$. The latter is similar to the well-known Freeman code used to address the 4- or 8-neighbours of a square pixel (see Section 11.2 of \cite{GonzalezWoods4} or Section 12.2 of \cite{GonzalezBookMatlab3}). Then each path $(t_1, t_2, \cdots , t_n)$ can be described by its \textit{\textbf{Freeman chain code}} $(f(t_1, t_2), f(t_2, t_3), \cdots , f(t_{n-1}, t_n))$, where $f(t_n,t_1)$ has to be added if the path is closed. Such chain codes are widely used for 4- or 8-paths in $\mathbb{Z}^2$ to determine geometrical object properties, for example, to find contour points of high curvature \cite{KletRosDigGeometry2004,GonzalezWoods4,GonzalezBookMatlab3}. As examples, Figures \ref{fig:triang-grid-orientations} and \ref{fig:triang-grid-border-mesh} use Freeman codes for (abstract) oriented graphs, the Freeman codes in Figure \ref{fig:Freeman-3-12-triangular} provide orientations for the edge- and vertex-adjacency graphs of a triangular tiling.

Using the Freeman codes, Step 2 of Algorithm \ref{alg:bound-tracing-for-z(p)} may start determining the number $b= f(t_0,q)$. Then it should augment $b:=(b+1)\!\!\mod v(t_0)$ iteratively, for each $b$, the tile $t'$ satisfying $f(t_0,t')=b$ has to be examined whether  it belongs to $\mathcal{C}$. The first found object tile $t'$ is taken as $t_1$. An analogous procedure should realize Step 3, starting with the number $b= f(t_n, t_{n-1})$ and iteratively increasing $b:= (b+1)\mod v(t_n)$ and analysing the tile $t'$ satisfying $f(t_n,t')=b$, until taking the first found object tile $t'$ to proceed to the End Condition Test. 

The simplest case is when $A$ is a $k$-adjacency: $k= v(t)$ for all $t\in \mathcal{T}$, then Algorithm \ref{alg:bound-tracing-for-z(p)} can be rewritten as Algorithm \ref{alg:bound-tracing-for-Freeman} which performs the same Border Mesh Tracing but using the Freeman code sequence that represents all $z(p)$, $p\in\mathcal{T}$, to search for each next tile. The resulting border mesh $(t_1, t_2, \cdots , t_n)$ can be described by its Freeman chain code $(f(t_1, t_2),$ $f(t_2, t_3), \cdots ,$ $f(t_{n-1},t_n),$ $f(t_n,t_1))$. Summarizing, Algorithm 1 is designed for the general case that the orientation is given as a set of circular orders $z(t)$ for all nodes $t$, but Algorithm 2 is a special version of Algorithm 1 for the case of an $k$-adjacency, where all nodes have the same valence $k$ and all circular orders can be described by the same type of Freeman code. 

\begin{algorithm}
\begin{algorithmic}[1]

\Require Object $\mathcal{C}\subset \mathcal{T}$, a finite set $\mathcal{N}$ with $\mathcal{C}\subset \mathcal{N}\subset \mathcal{T}$ that surrounds the object, a Freeman code sequence $(0,1, \cdots , k-1)$ indicating the order of the $k$ neighbours of $t$ for each $t\in\mathcal{N}$.

\Ensure Ordered list \textit{Cont} of tiles forming a border mesh of $\mathcal{C}$ in $G$.

\hrule
\Statex

\State \textbf{Step 1:} By appropriate scanning of $\mathcal{N}$, find a tile $t=t_0\in \mathcal{C}$ that has a neighbour $q\in (\mathcal{N}\setminus \mathcal{C})$. Initialize the list \textit{Cont}$=(t_0)$.

\State \textbf{Step 2:} Set $b$ as the Freeman code $f(t,q)$. Then increase $b:=(b+1)\!\!\mod k$ iteratively. For each such $b$, determine whether the tile $t'$ that satisfies $f(t,t')=b$, belongs to $\mathcal{C}$. While this is false, $b$ is augmented, maximally $k$ times, to continue searching for a tile of $\mathcal{C}$. If no object tile was found, STOP the algorithm returning the error message ``$\mathcal{C}$ consists of an isolated tile, it has no border mesh." Otherwise, when for the first time $\, t'\in \mathcal{C}$, add $t'$ to the list \textit{Cont} which becomes \textit{Cont}$= (t_0, t_1)$.

\State \textbf{Step 3:} For the current list \textit{Cont}$=(t_0,$ $t_1,$ $t_2, \cdots ,$ $t_n)$, determine the direction $b$ as the Freeman code $f(t_n,t_{n-1})$. Then perform iteratively $b:=(b+1)\!\!\mod k$. For each $b$ analyse whether the tile $t'$ that satisfies $f(t_n,t')=b$, belongs to $\mathcal{C}$. While $\, t'\not\in \mathcal{C}$, $b$ is increased to continue searching for a tile of $\mathcal{C}$. 
When for the first time $\, t'\in \mathcal{C}$, proceed to the End Condition Test.
 
\State \textbf{End Condition Test:}

\If {$t'\neq t_0$} add $\, t'$ to the list \textit{Cont}, then go to Step 3.

\Else $\, $ (now $t'= t_0$) add $\, t'$ to the list \textit{Cont}. Then run Step 3 with the current list \textit{Cont} only to obtain a new next tile $\, t'\in\mathcal{C}$. Then,

\If {$t'=t_1$} remove the last tile from the list \textit{Cont}, then STOP.

\Else $\, $ add $\, t'$ to the list \textit{Cont}, then go to Step 3.

\EndIf
\EndIf
\end{algorithmic}
\caption{Border Tracing Algorithm for an object $\mathcal{C}$ in a polygonal tiling $\mathcal{T}$ represented by an oriented $k$-adjacency graph $G=(\mathcal{T}, A, Z, M)$, where the cyclic order of the neighbours for each tile is represented by the same Freeman code sequence.}
\label{alg:bound-tracing-for-Freeman}
\end{algorithm}

\begin{figure}
\centering
\includegraphics[height=3.4cm]{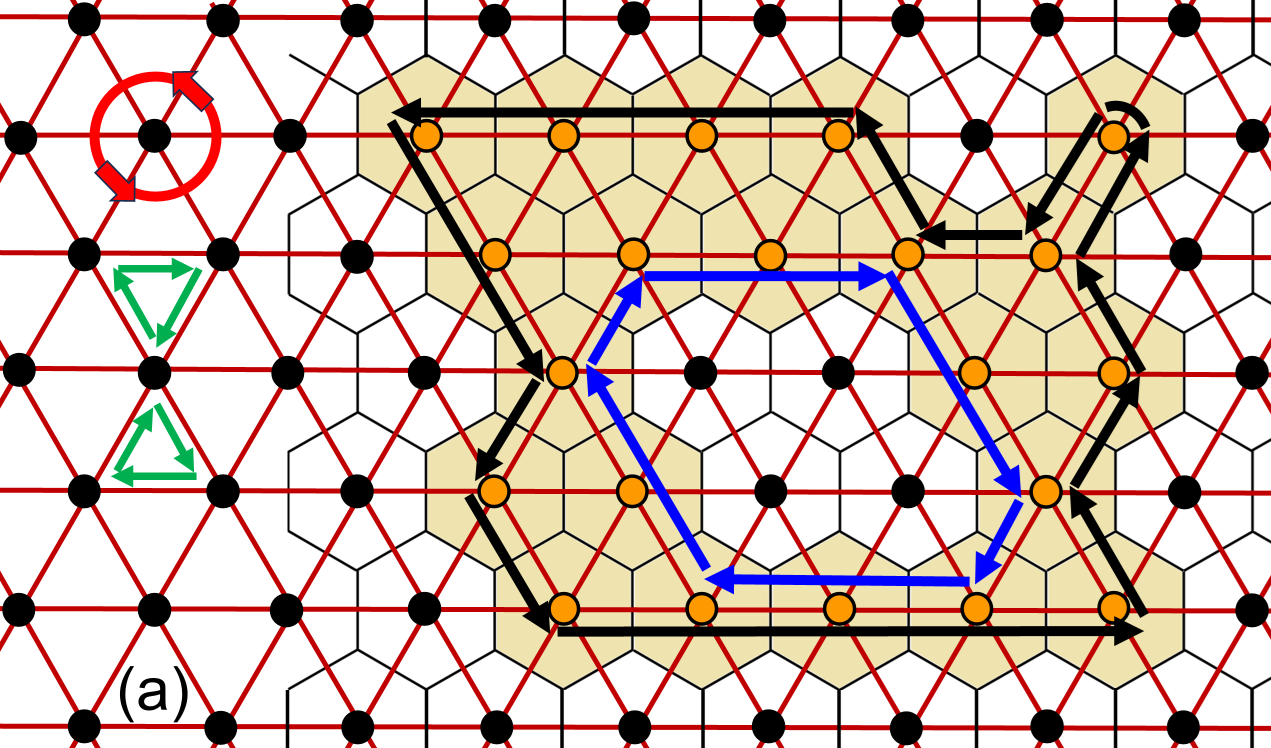}
\hskip0.1cm
\includegraphics[height=3.4cm]{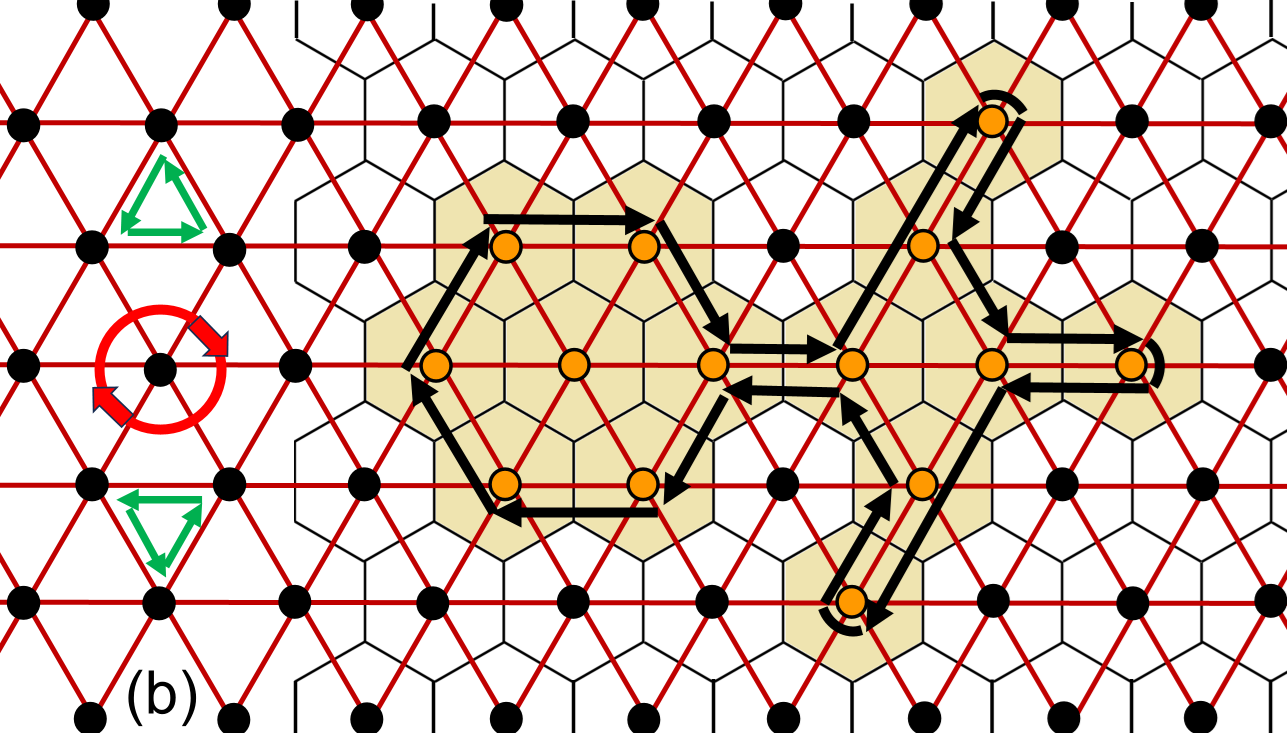}
\caption{The nodes of the edge-adjacency graph $G$ of a hexagonal tiling are drawn as dots, the graph edges as brown straight line segments, the underlying tiling is only partly shown. The counterclockwise orientation in (a) generates meshes of length 3 that circumscribe all the graph faces, illustrated by green arrows, all meshes of $G$ have this form. In (b), the clockwise orientation causes a distinct tracing sense of the meshes. In each graph, the nodes drawn as orange dots form a connected object whose tiles are shaded. The restricted orientation of each subgraph induced by the object generates border meshes which are depicted by black arrows. The object in (a) has a hole that is circumscribed by the border mesh drawn in blue.}
\label{fig:BorderExample-Hex-ObjA-B}
\end{figure}

\begin{figure}
\centering
\includegraphics[height=3.6cm]{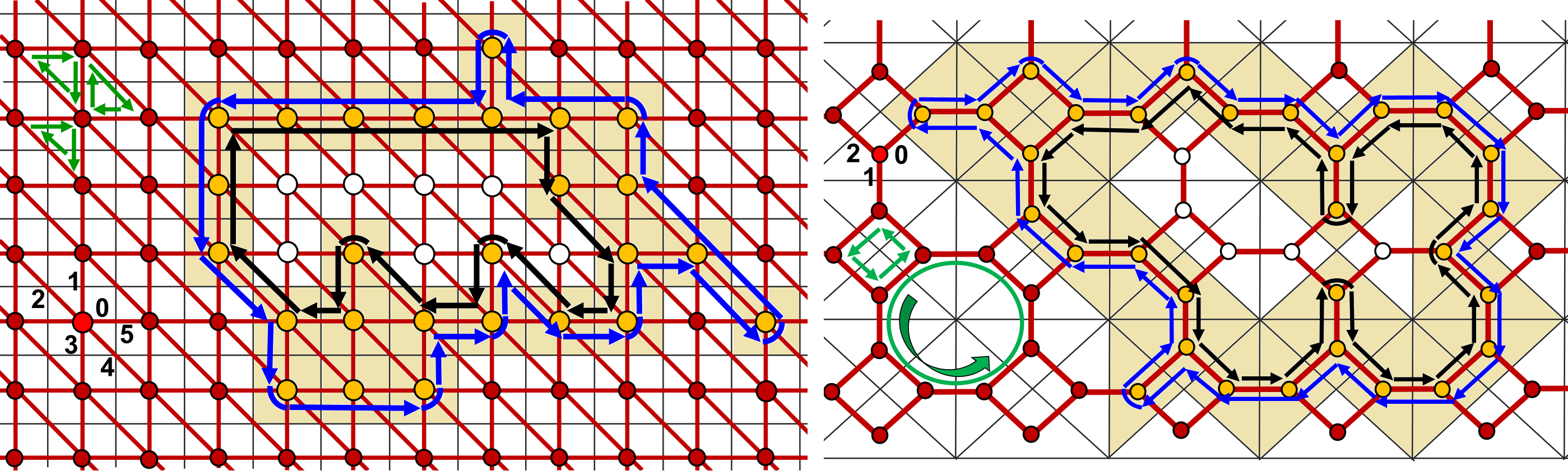}
\caption{In the left figure, for the left-6-adjacency graph $G$ of a square tiling, the counterclockwise orientation generates the triangular meshes drawn in green, which clockwise circumscribe all faces of the graph $G$. The nodes of a connected object are drawn in beige, the corresponding tiles are shaded, it has a hole whose nodes are illustrated in white colour. The object has two border meshes, one travels around the object and is shown by blue arrows, the other one, depicted in black, circumscribes the hole. The object includes other meshes (not depicted) of length three as those drawn in green, but these also belong to $G$ and hence are not border meshes. The right figure uses the same colours to illustrate the edge-adjacency graph, let us denote it again by $G$, of a triangular tiling. The clockwise orientation generates meshes of length 8 and 4, drawn in green, that counterclockwise circumscribe all faces of $G$, all meshes of $G$ are of this form. A connected object having two holes is shown with its two border meshes, one circumscribing the object and the other one the holes. The object contains a mesh as that of length 4 drawn in green, which is not a border mesh.}
\label{fig:Two-examples-orient-borders}
\end{figure}

For example, it is clear that Algorithm \ref{alg:bound-tracing-for-Freeman} determines each border mesh of the objects from Figure \ref{fig:BorderExample-Hex-ObjA-B}, as follows: for the object in (a), Algorithm \ref{alg:bound-tracing-for-Freeman} uses the Freeman code $(0,1,2,\cdots , 5)$ representing the counterclockwise order of the edge-neighbours of each node and starts with any pair $(t_0, q)$ of edge-neighbours. If $t_0$ lies in the border mesh drawn by black arrows and $q$ in the background but outside the hole, that black mesh is found. Starting with $t_0$ belonging to the border mesh drawn with blue arrows and $q$ lying inside the hole, this mesh is found. The object in Figure \ref{fig:BorderExample-Hex-ObjA-B}(b) has a unique border mesh (drawn black) generated by the clockwise orientation. Algorithm \ref{alg:bound-tracing-for-Freeman} finds this mesh starting with any edge-neighbours $t_0$ and $q$ such that $t_0$ belongs to this mesh and $q$ to the background. 

In a similar way, Algorithm \ref{alg:bound-tracing-for-Freeman} determines all border meshes of the objects in the 4-adjacency graph of Figure \ref{fig:border-mesh-SquareEx3}, using the Freeman code $(0,1,2,3)$ due to the counterclockwise orientation. For the oriented adjacency graphs of the square and the triangular tiling in Figure \ref{fig:Two-examples-orient-borders}, Algorithm \ref{alg:bound-tracing-for-Freeman} finds all border meshes employing appropriate Freeman codes and starting pairs of neighbours. Even for the non-homogeneous orientation of the 4-adjacency graph of a square tiling in Figure \ref{fig:square-grid-example-border-mesh}, it is easy to see that Algorithm \ref{alg:bound-tracing-for-z(p)} finds the border mesh that passes through all object nodes, starting with any 4-neighbours $p$ and $q$ such that $p$ belongs to the object and $q$ to the background.

The examples above showed that the border mesh found by Algorithm \ref{alg:bound-tracing-for-z(p)} may depend on the starting tiles $p,q$. With the exception of a few general theoretical works such as \cite{VossBuch} and \cite{SklanskyKib1976}, border tracing algorithms known from the literature act on a square or rectangular tiling $\mathcal{T}$, which naturally is given as a set of horizontal rows, where in each row any two consecutive tiles are edge-neighbours. Supposing that an object $\mathcal{C}\subset\mathcal{T}$ has been identified, corresponds to assume a binary image where, for example, object tiles have value 1 whereas background tiles have value 0. If the object is surrounded by the background, the search for starting tiles $p,q$ ($p$ having value 1, $q$ with value 0) to find a ``contour" or ``exterior boundary" is commonly performed by a top-down image scanning, each row from the left to the right, until a change of values from 0 to 1 is detected. To find an ``interior boundary", i.e., a border mesh circumscribing a hole, a similar search is applied to detect a starting pair $(p,q)$ with $q$ inside a hole. Nevertheless, it is possible that various border meshes share object tiles or that holes contain other objects. Therefore, an ingenious marking methodology of the already found border meshes is needed to find all of them, for example, as proposed in \cite{KletteZamperoni1996}.

\section{Contour and boundary for objects in polygonal tilings}
\label{sect:contour-boundary}

The example in Figure \ref{fig:square-grid-example-border-mesh} shows that a border mesh not always ``circumscribes the object", but Figures \ref{fig:triang-grid-border-mesh}, \ref{fig:example-boundTracVoss-wrong}, \ref{fig:border-mesh-SquareEx3}, \ref{fig:BorderExample-Hex-ObjA-B} and \ref{fig:Two-examples-orient-borders} suggest that certain adjacencies and orientations may generate special border meshes. 
The following theorem affirms that for any connected hole-free object $\mathcal{C}$, under certain conditions, Algorithm \ref{alg:bound-tracing-for-z(p)} finds a border mesh that circumscribes the object, in the sense that it follows the whole frontier $fr(|\mathcal{C}|)$ exactly once. Note that, if $A$ is the edge-adjacency, the supposition that $(\mathcal{T}\setminus \mathcal{C})$ is edge-connected, is equivalent to that $\mathcal{C}$ has no hole, but it is a stronger property if $A$ is the vertex-adjacency. 

\begin{theorem}
Let $A$ be the edge- or vertex-adjacency on a polygonal tiling $\mathcal{T}$, $G= (\mathcal{T}, A)$ be presented in $\mathbb{R}^2$ such that each node is the centre point of a tile and each edge is a straight line segment, and $G$ be oriented by the counterclockwise (resp., clockwise) orientation $Z$. Let $\mathcal{C}\subset \mathcal{T}$ be an $A$-connected object with at least two tiles and such that $(\mathcal{T}\setminus \mathcal{C})$ is edge-connected. If Algorithm \ref{alg:bound-tracing-for-z(p)} starts with edge-neighbours $t_0$ and $q$ such that $t_0\in \mathcal{C}$ and $q\not\in \mathcal{C}$, it finds a uniquely defined border mesh \textit{Cont} $=(t_0, t_1, t_2, \cdots , t_n)$ that circumscribes the object, which means the following: 
For each $i\in\{ 0,\cdots , n\}$, $t_i\cap fr(|\mathcal{C}|)$ contains a connected subset $F_i$ of the curve $\gamma = fr(|\mathcal{C}|))$, where $F_i$ is a vertex of $t_i$ or a union of sides of $t_i$ which are subsequent during counterclockwise (resp., clockwise) tracing the Jordan curve $fr(|t_i|)$, and such that the ordered sequence $(F_0, F_1,\cdots , F_n)$ provides a counterclockwise (resp., clockwise) tracing of $\gamma =  F_0 \cup F_1 \cup \cdots \cup F_n$.
\label{thm:Alg-finds-contour}
\end{theorem}

\begin{figure}
\centering
\includegraphics[height=4.8cm]{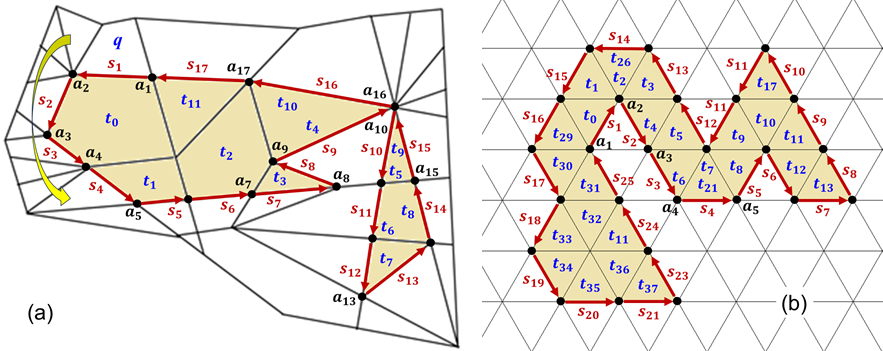}
\caption{Illustration for Theorem \ref{thm:Alg-finds-contour}, (a) shows a vertex-connected object $\mathcal{C}$ whose tiles are shaded beige and a part of the background that surrounds the object, the brown arrows indicate the counterclockwise tracing of the curve $\gamma = fr(|\mathcal{C}|)$, the cyclic sequence $(t_0, t_1, \cdots , t_{11})$ is the border mesh obtained by Algorithm \ref{alg:bound-tracing-for-z(p)} starting with $t_0$ and $q$. Similarly, $(t_0, t_1, \cdots , t_{43})$ is the border mesh of the edge-connected object in (b) determined when beginning with $t_0$ and $q$ given as the tile $\triangle (a_1, a_2, a_3)$; note that $t_{28}=t_0$ does not fulfil the ending condition of Algorithm \ref{alg:bound-tracing-for-z(p)}, but $t_{44}=t_0$ and $t_{45}=t_1$ imply $n=43$.}
\label{fig:TheoremProof}
\end{figure}

The proof of Theorem \ref{thm:Alg-finds-contour} is presented in detail in the Appendix. As an example, observe the object (a) in Figure \ref{fig:TheoremProof}, where $(t_0, t_1, \cdots , t_{11})$ is the border mesh found by Algorithm \ref{alg:bound-tracing-for-z(p)}. The weakly simple polygonal curve $\gamma = fr(|\mathcal{C}|)$ can be represented as $\gamma =  F_0 \cup F_1 \cup \cdots \cup F_{11}$, where each $F_i$ is a connected piece of $\gamma$ provided by the tile $t_i$. For example, $F_1= s_4\cup s_5$, $F_2= s_6$, $F_3= s_7\cup s_8$, $F_{11}= s_{17}$, $F_0= s_1\cup s_2\cup s_3$. 
Similarly, the boundary mesh in Figure \ref{fig:TheoremProof}(b) is given as $(t_0, t_1, \cdots , t_{28}, t_{29}, \cdots, t_{43})$, the curve $\gamma = fr(|\mathcal{C}|)$ is traced as $F_0 \cup F_1 \cup \cdots \cup F_{43}$, where $F_0= s_1$, $F_1 = F_2= F_3 = \{ a_2\}$, $F_4= s_2$, $F_5 = \{ a_3\}$, $F_{13} = s_7\cup s_8$, for example.

The supposition of Theorem \ref{thm:Alg-finds-contour} that $t$ and $q$ are edge-neighbours, is important; starting Algorithm \ref{alg:bound-tracing-for-z(p)} with vertex-neighbours $t,q$,  does not guarantee to find a border mesh that circumscribes the whole object, as examples in Section \ref{sect:contour-triangular-non-planar} show. 
Theorem \ref{thm:Alg-finds-contour} justifies the following definition of contour, which is inspired by the ``boundary curve" defined in \cite{AlexanderThaler1971} (p. 107) and the contour following in \cite{VossSuesseBuchBV} (p. 117) for 4-connected objects of square pixels.

\begin{definition}
Let $A$ be the edge- or vertex-adjacency on a polygonal tiling $\mathcal{T}$, $G= (\mathcal{T}, A)$ be presented in $\mathbb{R}^2$ such that each node is the centre point of a tile and each graph edge is a straight line segment, and $G$ be oriented by the counterclockwise or clockwise orientation $Z$. For any $A$-connected object $\mathcal{C}\subset \mathcal{T}$ with at least two tiles and such that $(\mathcal{T}\setminus \mathcal{C})$ is edge-connected, the border mesh \textit{Cont} determined by Algorithm \ref{alg:bound-tracing-for-z(p)} starting with edge-neighbours $t\in \mathcal{C}$ and $q\not\in \mathcal{C}$, is called

\noindent \textbf{--} the \textbf{\textit{contour}} or \textbf{\textit{$A$-contour}} of $\mathcal{C}$, or its \textbf{$k$-\textit{contour}} if $A$ is a $k$-adjacency, in case that $Z$ is the counterclockwise orientation;

\noindent \textbf{--} the \textbf{\textit{reversed contour}} or \textbf{\textit{reversed $A$-contour}} of $\mathcal{C}$, or its \textbf{\textit{reversed $k$-contour}} if $A$ is a $k$-adjacency, when $Z$ is the clockwise orientation.
\label{def:contour-found-by-Alg}
\end{definition}

The reversed contour contains the same tiles as the contour but in reversed order. In the corresponding case, the (reversed) $A$-contour also is called the (reversed) \textbf{\textit{edge- or vertex-contour}}. Note that a (reversed) contour is a closed path of object tiles, but this path is not necessarily simple, because the object is allowed to have end tiles or thin parts where the contour must pass twice.

A mesh in an oriented graph of a polygonal tiling $\mathcal{T}$ is a sequence of polygons. Then the question arises how border meshes of an object $\mathcal{C}\subset \mathcal{T}$ are related to $fr(|\mathcal{C}|)$, the topological frontier of the union of object tiles in the Euclidean plane $\mathbb{R}^2$. 
The following boundary definition establishes a connection between an object being a set of tiles and the plane where it is embedded.  

\begin{definition} (from \cite{SklanskyChazHans1972,SklanskyKib1976}) Let $\mathcal{T}$ be a polygonal tiling represented by an adjacency graph $(\mathcal{T}, A)$, and $\mathcal{C}\subset \mathcal{T}$ an object. The set of tiles of $\mathcal{C}$ that intersect the topological frontier $fr(|\mathcal{C}|)$, is called the \textbf{boun\-da\-ry} $\mathcal{B}(\mathcal{C})$ of $\mathcal{C}$. Any closed $A$-path that consists of all tiles of $\mathcal{B}(\mathcal{C})$, is named a \textbf{boun\-da\-ry path} of $\mathcal{C}$ in $(\mathcal{T}, A)$. 
\label{def:boundary-Sklansky}
\end{definition}

\begin{figure}
\centering
\includegraphics[height=2.3cm]{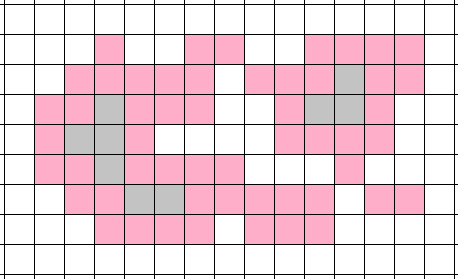}
\includegraphics[height=2.3cm]{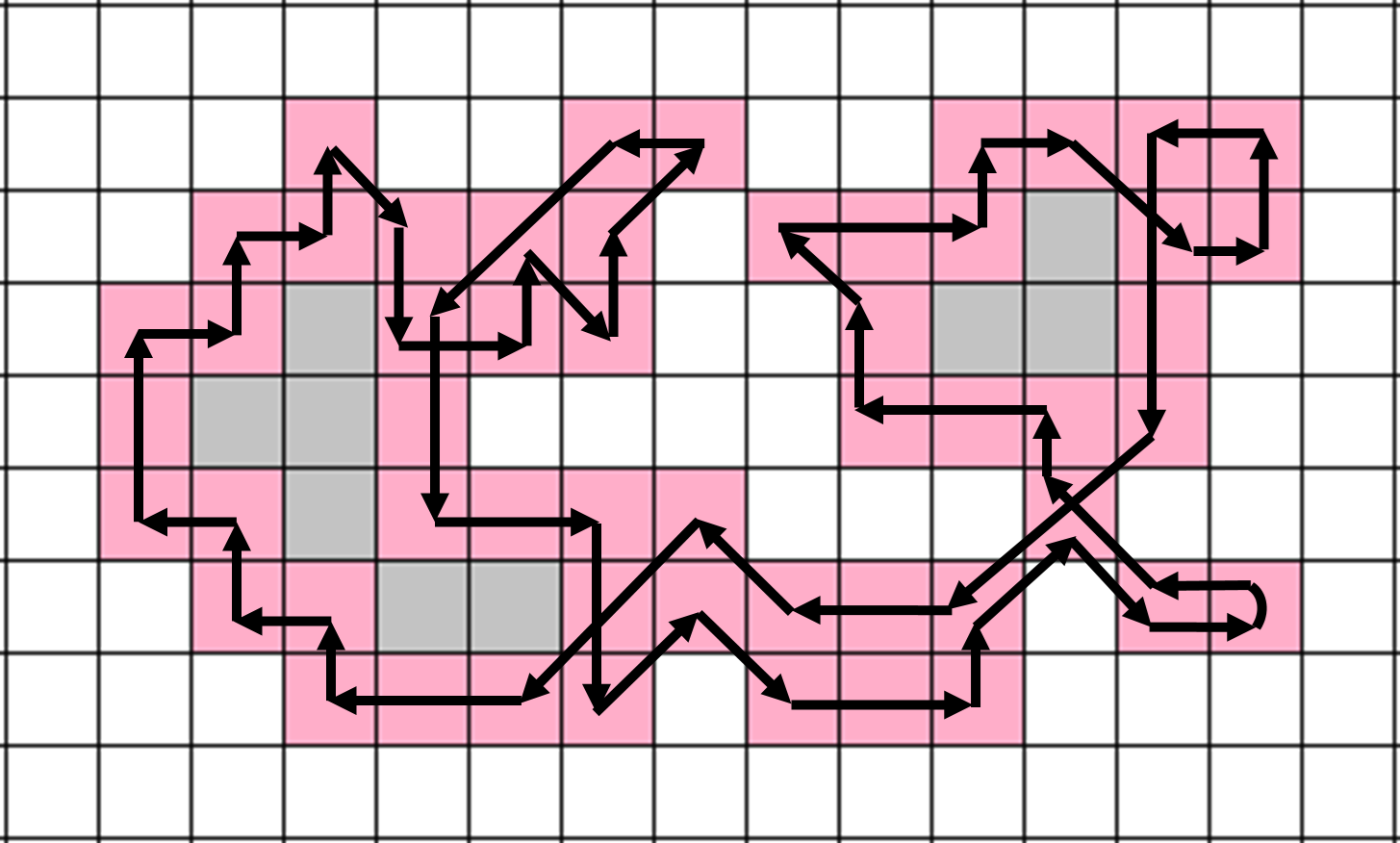}
\includegraphics[height=2.3cm]{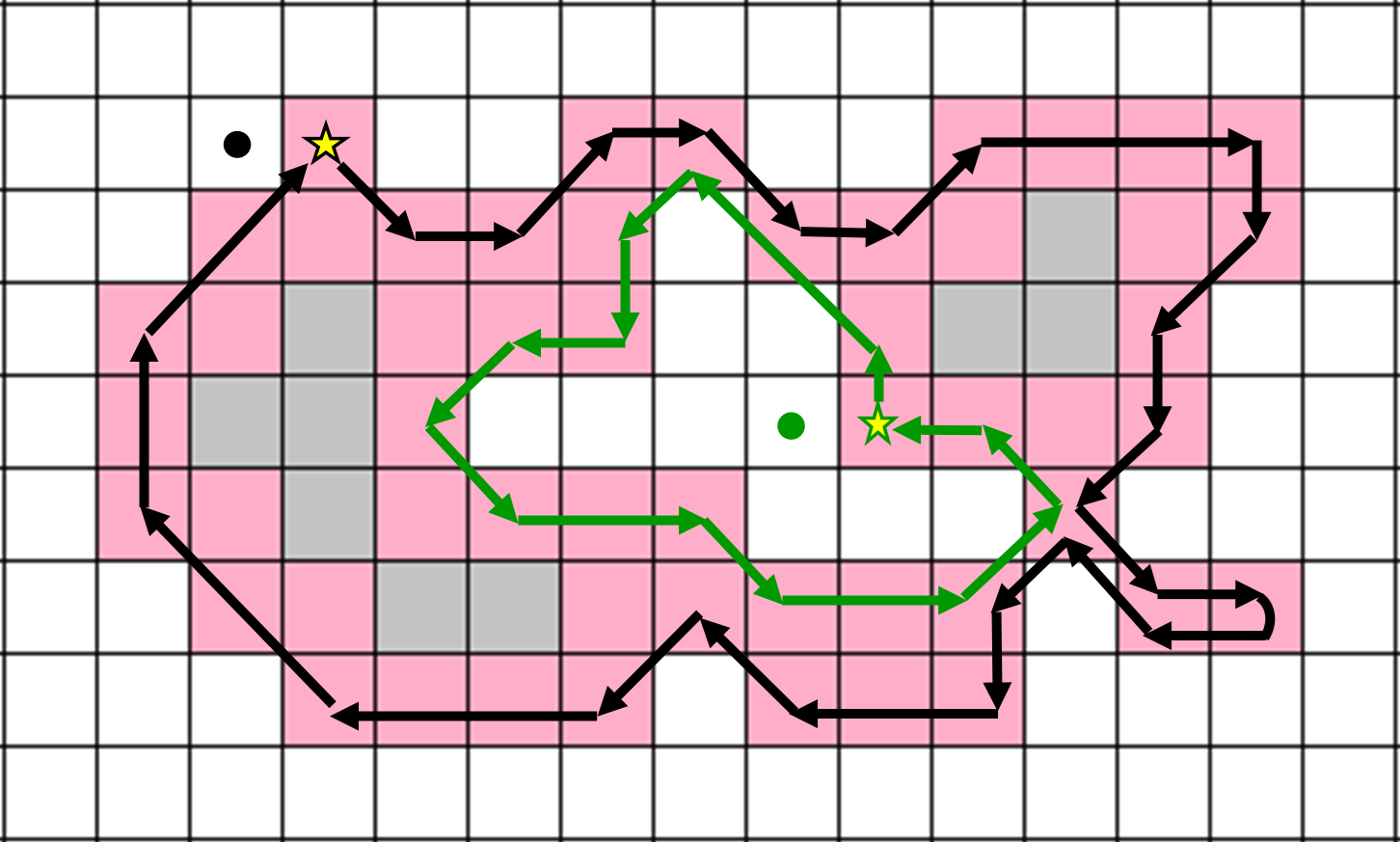}
\caption{The tiles of an object $\mathcal{C}$ in a square tiling $\mathcal{T}$ are shaded grey and pink, the latter ones belong to the boundary of $\mathcal{C}$ due to Definition \ref{def:boundary-Sklansky}. Let $A$ be the vertex-adjacency on $\mathcal{T}$, $\mathcal{C}$ is connected in $(A, \mathcal{T})$. The middle figure shows a boundary path of $\mathcal{C}$ in $(A, \mathcal{T})$; this path would not be a result of Algorithm \ref{alg:bound-tracing-for-z(p)}. For the same graph $(A, \mathcal{T})$, the right figure presents two border meshes of $\mathcal{C}$ in black and green colours, each one can be determined by Algorithm \ref{alg:bound-tracing-for-z(p)} using a starting pair $(t,q)$ with $t$ marked by a star and its left edge-neighbour drawn as a big dot. Each of these border meshes is not a boundary path because it does not contain all boundary tiles. Note that under the edge-adjacency, $\mathcal{C}$ is not connected and hence has no boundary path.}
\label{fig:Ex1-square-tiling}
\end{figure}

While $\mathcal{B}(\mathcal{C})$ is a uniquely defined set of object tiles which does not depend on $A$, the adjacency determines the connectivity of $\mathcal{B}(\mathcal{C})$ and the boun\-da\-ry paths. If $\mathcal{B}(\mathcal{C})$ is not $A$-connected then $\mathcal{C}$ has no boun\-da\-ry path, see Figure \ref{fig:Ex1-square-tiling}. Otherwise, $\mathcal{C}$ may have several boun\-da\-ry paths with distinct properties. 
As consequence of Theorem \ref{thm:Alg-finds-contour}, all tiles of the (reversed) $A$-contour of $\mathcal{C}$ belong to the boundary $\mathcal{B}(\mathcal{C})$, and, 
every boundary tile sharing a side with $fr(|\mathcal{C}|)$ is included in the (reversed) $A$-contour.

\section{Border meshes and contours for planar adjacency graphs of polygonal tilings}
\label{sect:contour-planar-adj-graph}

Since the tiles of $\mathcal{T}$ are convex simple polygons, every $t\in \mathcal{T}$ has a centre point $c(t)$ lying in $t$; each coordinate of $c(t)$ is the arithmetic mean of the corresponding coordinates of all vertices that define the polygon $t$. Given an adjacency $A$ on $\mathcal{T}$, joining the centre points of neighbouring tiles by a straight line segment, eventually provides a planar adjacency graph whose faces are polygons. 
The following two lemmas are direct consequences of the definitions of meshes and polygonal tilings. 

\begin{lemma}
The edge-adjacency graph $G$ of any polygonal tiling is planar. Repre\-sen\-ting each tile by its centre point and each graph edge by a straight line segment joining neighbouring tiles, provides a planar representation of $G$ in $\mathbb{R}^2$.
\label{lemma:edge-adj-gives-planar-graph}
\end{lemma}

The edge-adjacency is a 4-adjacency on rectangular tilings, a 3-adjacency on triangular tilings and a 6-adjacency on hexagonal tilings. Also other adjacency graphs of polygonal tilings are planar and have a representation as affirmed in Lemma \ref{lemma:edge-adj-gives-planar-graph}. As an example, adding only two diagonally opposite vertex-neighbours to the edge-adjacency on a rectangular tiling, a 6-adjacency is obtained providing a planar graph; the two possibilities are called the left-6-adjacency and the right-6-adjacency, see Figure \ref{fig:Two-examples-orient-borders}. 

\begin{lemma}
Suppose that the adjacency graph $G= (\mathcal{T}, A)$ of a polygonal tiling $\mathcal{T}$ is planar and represented in $\mathbb{R}^2$ identifying each tile with its centre point and each graph edge with a straight line segment. If $\, Z$ is the counterclockwise or clockwise orientation on $G$, then $Z$ generates meshes that circumscribe all faces of $G$, equivalently, all its smallest cycles. All meshes of $(\mathcal{T}, A, Z)$ are of this form, they circulate in clockwise (resp., counterclockwise) sense if $\, Z$ is counterclockwise (resp., clockwise).
\label{lemma:planar-graph-clock-meshes-around-faces}
\end{lemma}

Figure \ref{fig:triang-grid-border-mesh} shows these meshes having length 3 in a 6-adjacency graph that corres\-ponds to the edge-adjacency on a hexagonal tiling, see also Figure \ref{fig:BorderExample-Hex-ObjA-B}. Each mesh has length 3 also in other planar 6-adjacency graphs, such as for the square tiling in the left part of Figure \ref{fig:Two-examples-orient-borders}. In the 4-adjacency graph of the square tiling, see Figure \ref{fig:border-mesh-SquareEx3}, all meshes form squares. The right part of Figure \ref{fig:Two-examples-orient-borders} exposes the edge-adjacency graph of a triangular tiling where the length of a mesh is 4 or 8, although each node has three neighbours. 
The example of Figure \ref{fig:square-grid-example-border-mesh} shows that the affirmation of Lemma \ref{lemma:planar-graph-clock-meshes-around-faces} is not guaranteed for orientations which are distinct from the clockwise and counterclockwise orientations.

\begin{theorem}
Suppose that the edge-adjacency graph $G= (\mathcal{T}, A)$ of a polygonal tiling $\mathcal{T}$ is represented in $\mathbb{R}^2$ such that each node is the centre point of a tile and each graph edge a straight line segment, and $G$ is oriented by the counterclockwise or clockwise orientation $Z$. Let $\mathcal{C}\subset \mathcal{T}$ be a connected object having at least two tiles and no hole. Then the contour \textit{Cont} of $\mathcal{C}$ separates $\mathcal{C}$ from the background $\mathcal{D} = (\mathcal{T}\setminus \mathcal{C} )$: deleting all graph edges that join some tile of $\mathcal{D}$ with some tile of \textit{Cont}, the resulting graph consists of the two components $\mathcal{C}$ and $\mathcal{D}$. 
\label{thm:planar-graph-contour-separates}
\end{theorem}

\begin{proof} 
That $\mathcal{C}$ has no (edge-) hole is equivalent to that $\mathcal{D}$ is edge-connected, which ensures the hypotheses of Theorem \ref{thm:Alg-finds-contour}. By Lemma \ref{lemma:edge-adj-gives-planar-graph}, $G$ is planar. Therefore, the Separation Theorem (Theorem 2.2.-7) from \cite{VossBuch} can be applied, hence each border mesh of $\mathcal{C}$ separates $\mathcal{C}$ from at least one complementary component, i.e., deleting all graph edges joining a background node and a node belonging to this border mesh, the resulting structure has at least two components. Since $\mathcal{D}$ is the unique complementary component, the border mesh \textit{Cont} separates $\mathcal{C}$ from $\mathcal{D}$.
\end{proof}

As consequence of Theorem \ref{thm:Alg-finds-contour}, an edge-contour is a closed edge-path lying within the boundary. The properties of the following lemma were stated in \cite{Wiederhold_CyS2024} for certain triangular tilings, but now are generalised and more detailed, showing that the (reversed) edge-contour of an edge-connected object without holes in polygonal tilings is a boundary edge-path.

\begin{lemma} Let $\mathcal{T}$ be a polygonal tiling equipped with the edge-adjacency and the counterclockwise or clockwise orientation, and $\mathcal{C}\subset \mathcal{T}$ a connected object that has at least two tiles and no hole. Then the following holds:

\noindent (1) The boundary $\mathcal{B}(\mathcal{C})$ coincides with the set of tiles that belong to the edge-contour of $\mathcal{C}$, and also with the set of tiles of the reversed edge-contour. 

\noindent (2) $\mathcal{B}(\mathcal{C})$ is edge-connected.

\noindent (3) Any boundary edge-path that traces the boundary counterclockwise, i.e., which corresponds to visit $fr(|\mathcal{C}|)$ counterclockwise, coincides with the edge-contour of $\mathcal{C}$. Any boundary edge-path that traces the boundary clockwise, coincides with the reversed edge-contour of $\mathcal{C}$.
\label{lemma:edge-contour-is-boundary-edge-path}
\end{lemma}

\begin{proof}
(1) implies (2) since the edge-contour is an edge-path. We will prove (1) and (3) only for the contour; analogous arguments would show the facts for the reversed contour. Let the edge-adjacency graph $(A,\mathcal{T})$ be counterclockwise oriented. Using the notations from the proof of Theorem \ref{thm:Alg-finds-contour}, let the cyclic sequence $S=(s_1, s_2, s_3, \cdots , s_m)$ represent the sides of object tiles for counterclockwise tracing the curve $\gamma = fr(|\mathcal{C}|) = s_1\cup s_2\cup s_3\cup \cdots \cup s_m$ and \textit{Cont} $=(t_0, t_1, \cdots t_n)$ be the edge-contour of $\mathcal{C}$. 

\noindent (1): By Theorem \ref{thm:Alg-finds-contour}, all tiles of \textit{Cont} intersect the curve $\gamma$ and hence belong to the boundary $\mathcal{B}(\mathcal{C})$. On the other hand, the hypotheses imply that $(\mathcal{T}\setminus \mathcal{C})$ is edge-connected and $\gamma $ is a Jordan curve, which is touched from its interior (being a well-defined bounded open subset of $\mathbb{R}^2$ encircled by $\gamma$) by every boundary tile. Part (2) of the proof of Theorem \ref{thm:Alg-finds-contour} constructs the representation $\gamma = F_0\cup F_1\cup \cdots \cup F_n$ where for $k\in\{ 0,1,\cdots n\}$, $F_k$ is a union $s_i\cup s_{i+1}\cup \cdots \cup s_j$ ($1\leq i<j$) of sides of the contour tile $t_k$ which are subsequent in $S$ and in counterclockwise tracing the curve $fr(|t_k|$), or, $F_k$ is a unique vertex of $t_k$. The latter case may occur for several tiles $t_x , t_{x+1} , \cdots , t_y$ including $t_k$, which have the common vertex $a$ lying in $\gamma$ : $F_x = F_{x+1} = F_{x+2} =\cdots = F_y = \{ a\}$, but satisfying that $a$ is a vertex of the last side of $F_{x-1}$ and of the first side of $F_{x+1}$, i.e., $F_{x-1}$ and $F_{x+1}$ are unions of sides of contour tiles. 
Therefore, for any tile $t\in \mathcal{B}(\mathcal{C})$, no matter whether $t$ shares a side or only a vertex with $\gamma$, this side or vertex must belong to $F_k$ for some $k\in\{ 0,1,\cdots n\}$, but $F_k\subset t_k$, hence $t = t_k\in $ \textit{Cont}. 

\noindent (3): Let the cyclic sequence $B =(b_0, b_1, b_2, \cdots , b_n)$ represent a boundary edge-path of $\mathcal{C}$ that counterclockwise traces the boundary, i.e., the tiles of $B$ meet $\gamma $ such that for $i=0, 1, 2,\cdots ,n$, $b_i\cap fr(|\mathcal{C}|)$ includes a set $A_i$ being a single vertex or a connected union of sides of $b_i$, resulting in $A_0\cup A_1\cup A_2\cup\cdots \cup A_n = \gamma$. By the hypothesis, for every $b_i\in B$, $b_{i+1}\in B$ is the first object tile found when examining the edge-neighbours of $b_i$ in counterclockwise order. This coincides with the procedure of Algorithm \ref{alg:bound-tracing-for-z(p)} to detect each next contour tile. The tile $t_0\in\mathcal{B}(\mathcal{C})$ used in the algorithm belongs both to $B$ and \textit{Cont}, which consequently, up to an appropriate shifting, coincides with $B$. 
\end{proof}

Lemma \ref{lemma:edge-contour-is-boundary-edge-path} implies the following characterization which permits to find tiles of the edge-contour without using Algorithm \ref{alg:bound-tracing-for-z(p)} or the curve $fr(|\mathcal{C}|)$.

\begin{lemma} Let $\mathcal{C}$ be an edge-connected object having at least two tiles and no hole, in a polygonal tiling $\mathcal{T}$, and $t\in \mathcal{C}$. Then $t$ belongs to the edge-contour of $\mathcal{C}$ (or to its reversed edge-contour) if and only if $t$ has a vertex-neighbour $q\in (\mathcal{T}\setminus \mathcal{C})$.
\label{lemma:edge-cont-tile-has-backgr-vertex-neighbour}
\end{lemma}

\begin{proof}
If $t$ belongs to the edge-contour of $\mathcal{C}$ then $t$ has a common point with $fr(|\mathcal{C}|)$ which is a vertex of $t$, hence $t$ has a vertex-neighbour $q\in (\mathcal{T}\setminus \mathcal{C})$. On the other hand, if $t\in \mathcal{C}$ has a vertex-neighbour $q\in (\mathcal{T}\setminus \mathcal{C})$ then $t$ meets $fr(|\mathcal{C}|$, hence $t\in \mathcal{B}(\mathcal{C})$. By Lemma \ref{lemma:edge-contour-is-boundary-edge-path} and because $fr(|\mathcal{C}|$ is a Jordan curve, there is a boundary edge-path that counterclockwise travels through the boundary and contains $t$. Then this edge-path coincides with the edge-contour of $\mathcal{C}$ which hence contains $t$.
\end{proof}

If the object $\mathcal{C}$ has holes and Algorithm \ref{alg:bound-tracing-for-z(p)} starts with a background tile $q$ belonging to some hole of $\mathcal{C}$, which is a finite component of $(\mathcal{T}\setminus \mathcal{C})$, it finds a border mesh that circumscribes one or several holes in a tracing sense opposite to the graph orientation.
Figures \ref{fig:triang-grid-border-mesh}, \ref{fig:example-boundTracVoss-wrong}, \ref{fig:border-mesh-SquareEx3}, \ref{fig:BorderExample-Hex-ObjA-B} and \ref{fig:Two-examples-orient-borders} expose planar representations of edge-adjacency graphs doted by the counterclockwise or clockwise orientation, where the edge-contours or reversed edge-contours, and also some border meshes circumscribing holes. 

\begin{figure}
\centering
\includegraphics[height=2.7cm]{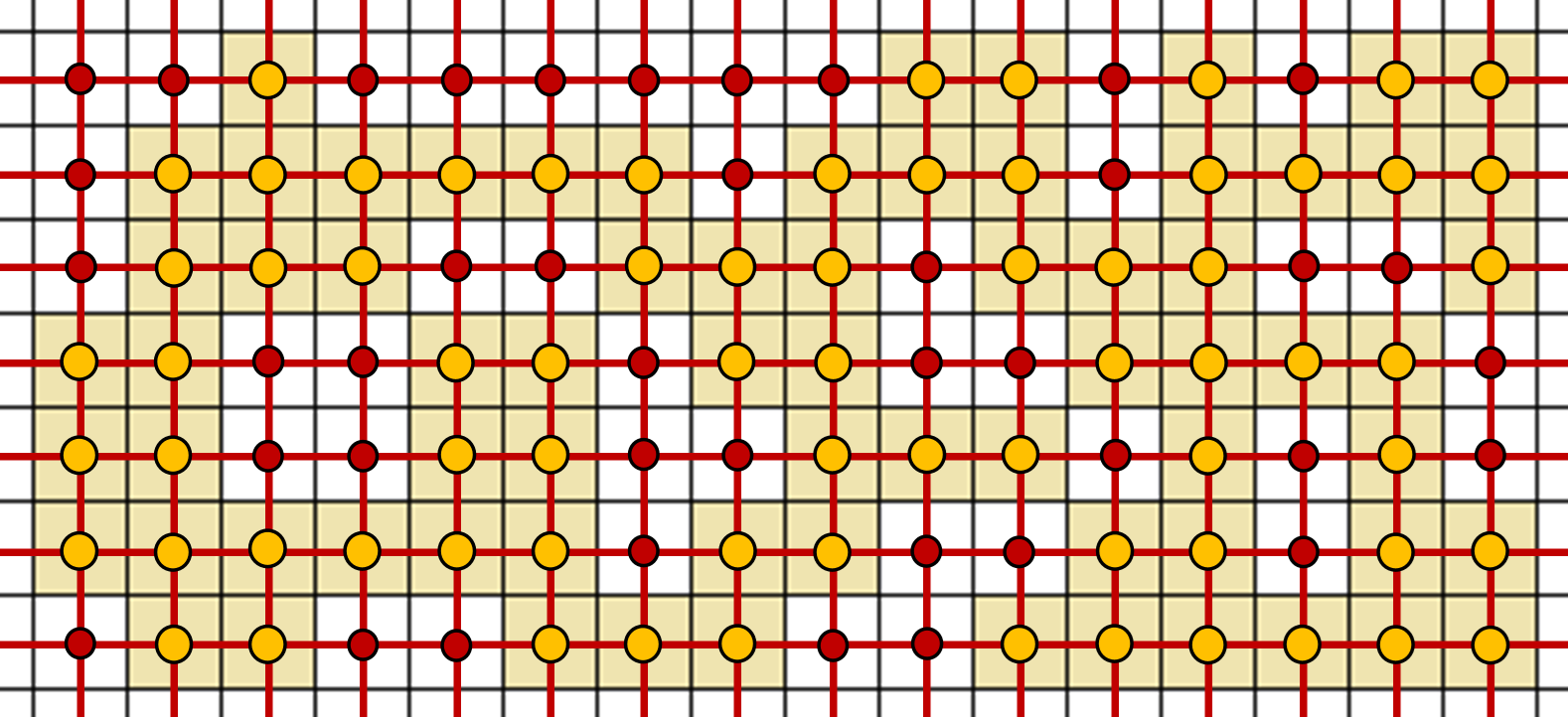}
\hskip0.1cm
\includegraphics[height=2.7cm]{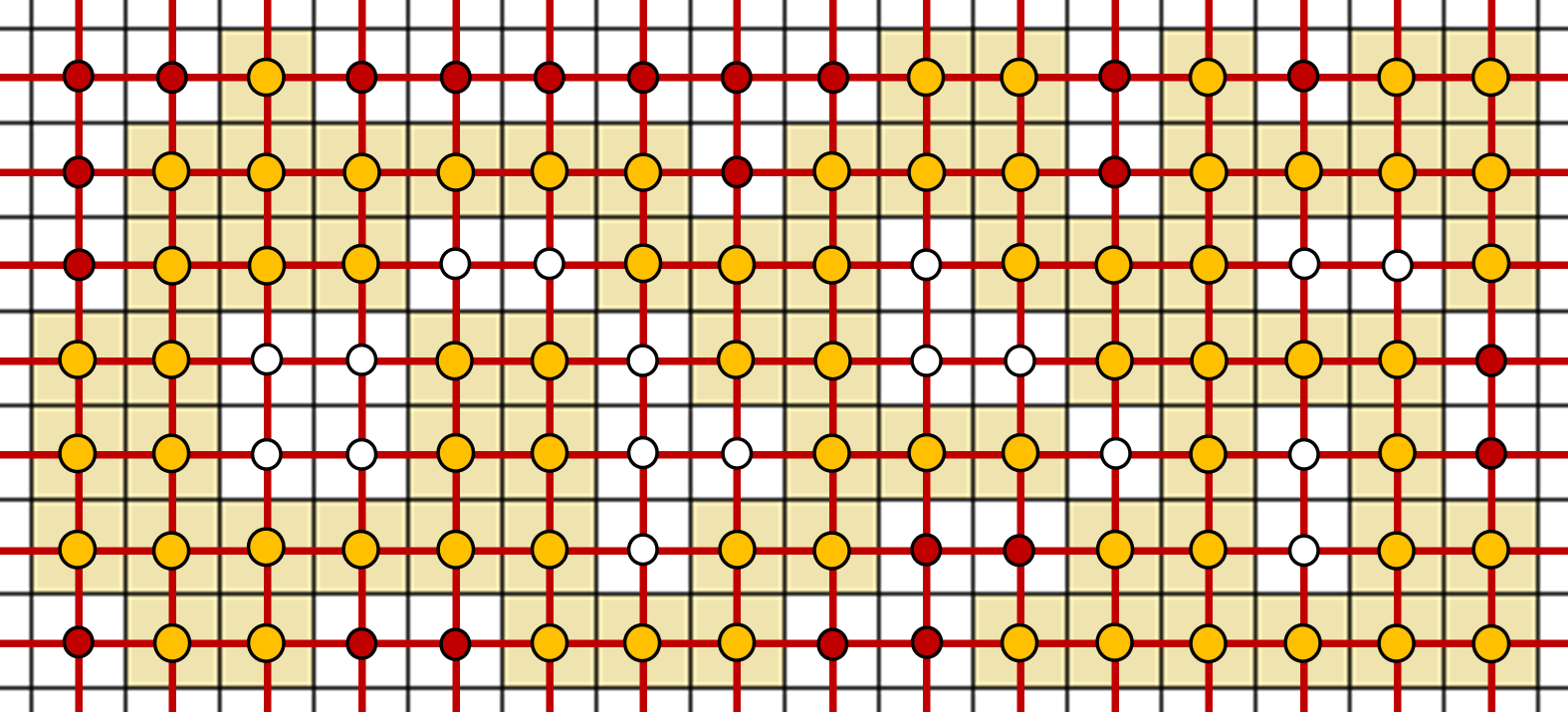}
\caption{A connected object in the 4-adjacency graph of a square tiling, the object tiles are shaded beige, the object nodes are marked in beige, the background tiles in brown. In the right figure, all nodes belonging to some hole (i.e., finite complementary 4-component) are coloured white, the object has seven holes.}
\label{fig:Ex5-obj-4complement}
\end{figure}

\begin{figure}
\centering
\includegraphics[height=2.7cm]{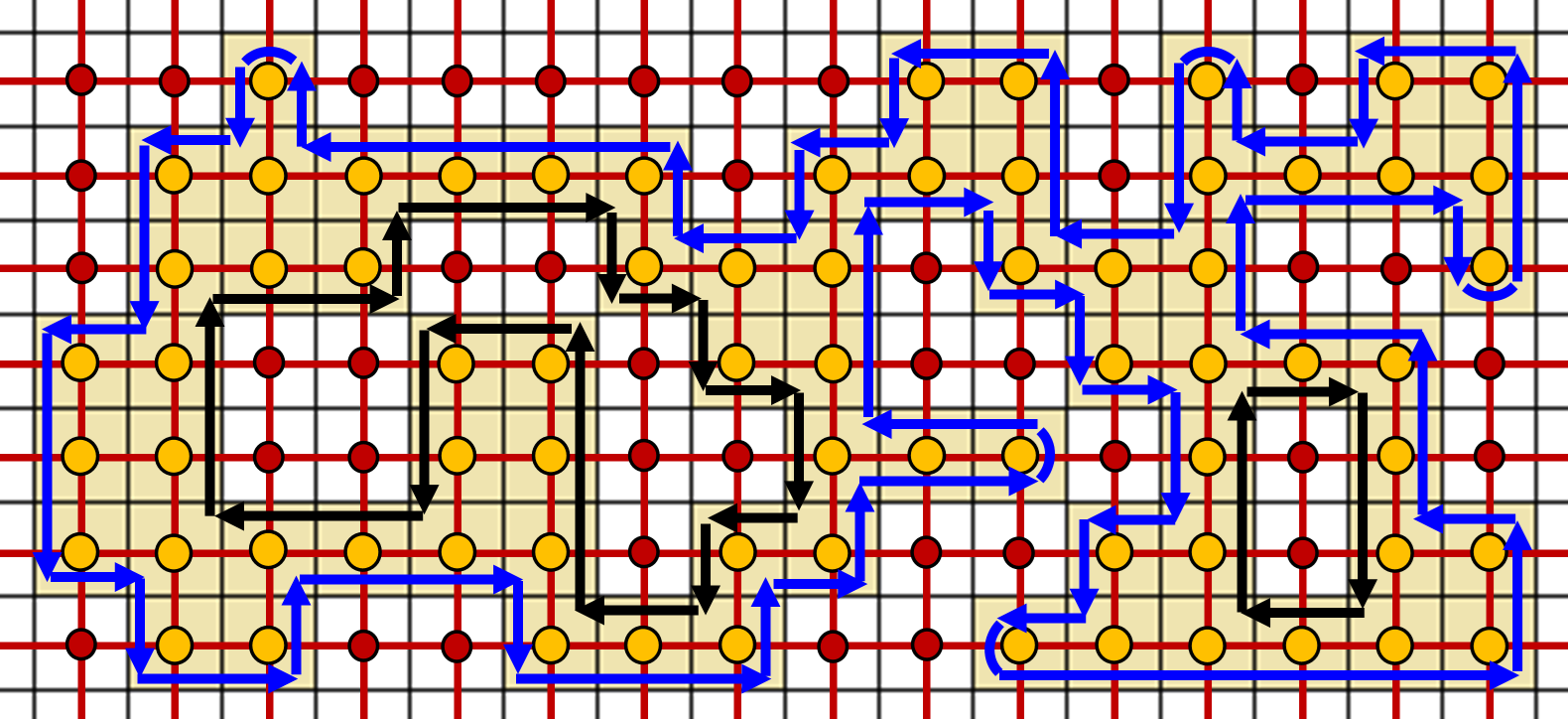}
\hskip0.1cm
\includegraphics[height=2.7cm]{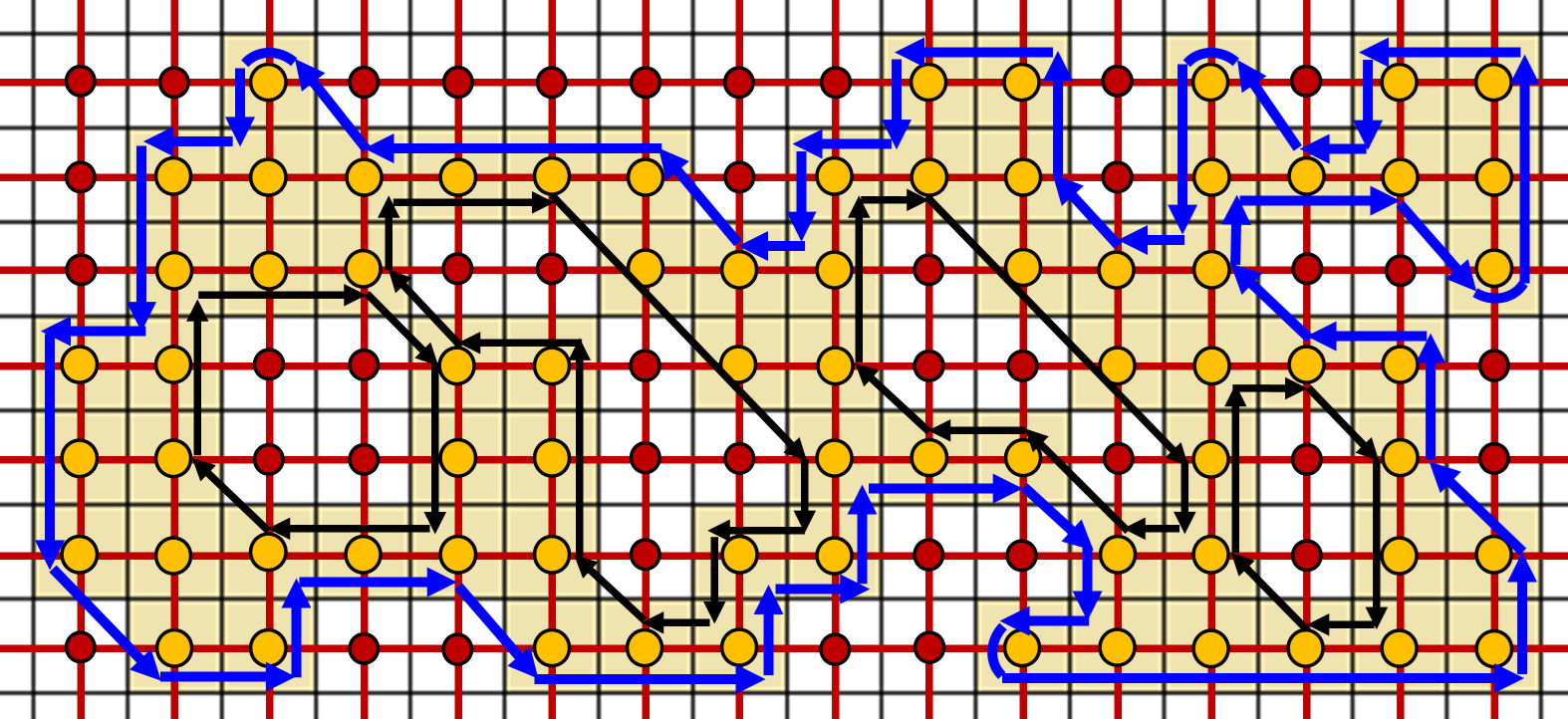}
\caption{Left figure: the object from Figure \ref{fig:Ex5-obj-4complement} under the 4-adjacency has three border meshes, the contour is drawn in blue, the other ones in black. Right figure: all border meshes of the same object considered now in the left-6-adjacency graph from Figure \ref{fig:Two-examples-orient-borders}, the diagonal graph edges are not drawn.}
\label{fig:Ex5-obj-4Border-6Border}
\end{figure}

Applying the Separation Theorem (Theorem 2.2.-7) from \cite{VossBuch}, each border mesh separates a connected object $\mathcal{C}$ from at least one complementary component. The relation between border meshes circumscribing holes and the holes themselves is not always bijective. For example, the object in Figure \ref{fig:Ex5-obj-4complement} has several holes under the 4-adjacency, its border meshes are shown in Figure \ref{fig:Ex5-obj-4Border-6Border}. Observe that each border mesh circumscribing holes certainly separates the object from at least one hole, but one border mesh circumscribes several holes at the same time, other holes are ``treated like caves" and hence not represented by such border meshes. The right part of Figure \ref{fig:Ex5-obj-4Border-6Border} shows the same object considered in the left-6-adjacency graph where there is a bijective relation between such border meshes and the holes. In the right part of Figure \ref{fig:Two-examples-orient-borders}, both holes of the object are circumscribed by the same border mesh.

The non-bijective relation between the border meshes and the holes under the 4-adjacency in Figure \ref{fig:Ex5-obj-4Border-6Border} obey the well-known topological paradoxes when only the edge-adjacency is used for a rectangular tiling. These paradoxes vanish when the edge-adjacency is used for all object tiles and the vertex-adjacency for the background, or vice versa. The mixed $(4,8)$- or $(8,4)$-adjacency for square or rectangular pixels was suggested and theoretically justified many years ago in articles and textbooks such as \cite{RosenfeldKak1982,RosenfeldBook79}. This involves non-planar adjacency graphs, which finally were discarded in \cite{VossBuch}; we will consider non-planar graphs in the next sections. Nevertheless, further investigation is needed to generalize contours to object with holes in general polygonal tilings, and to study the border meshes that circumscribe the holes.

An important observation on hexagonal tilings is that any two hexagons that touch each other, also have a common side, hence the edge-adjacency coincides with the vertex-adjacency. This implies that any adjacency satisfying Definition \ref{def:polyg-adjacency} on a hexagonal tiling generates a planar adjacency graph.

\section{Border tracing in rectangular tilings including non-planar adjacency graphs}
\label{sect:contour-rectangular-non-planar}

In this section, $\mathcal{T}$ is a rectangular tiling, it can be assumed to be arranged as a set of horizontal rows where in each row, any two consecutive tiles are 4-neighbours. 

Boundary tracing algorithms using the 4- and 8-adjacencies on pixels from $(c\mathbb{Z})^2$, which correspond to the edge- and vertex-adjacencies on square tilings, have been developed since the beginning of digital image analysis in textbooks as \cite{RosenfeldKak1982,PavlidisBook1982,RosenfeldBook79} and articles as \cite{Rosenfeld1970Connectivity,AlexanderThaler1971,Rosenfeld1973ArcCurve,Rosenfeld1974Adjacency}, see also the summary in \cite{KongRosDigTop89} (p. 372-373). Methods to label the already traced borders in order to find all borders by repeated application of border tracing, were proposed, for example, in  \cite{RosenfeldKak1982,PavlidisBook1982,KletteZamperoni1996,Suzuki85,Chinos2002}.

The classical ``Border following" algorithms from \cite{RosenfeldKak1982,AlexanderThaler1971} for 4- and for 8-connected objects essentially coincide with our Algorithm \ref{alg:bound-tracing-for-z(p)}. Even the ``Stopping criterion", first formulated there in a distinct manner, is equivalent to having found two successive border pixels that had been found at the beginning in the same order, which explicitly is written in \cite{RosenfeldKak1982} and coincides with the ``End Condition Test" of our Algorithm \ref{alg:bound-tracing-for-z(p)}. This ending criterion is not considered in most published boundary tracing algorithms; which employ the simplified condition that the starting border pixel is found again. As already mentioned in Section \ref{sect:border-trace-polyg-tiling}, the simplified condition is sufficient if the border path is simple, since such a path does not repeat pixels, but this cannot be guaranteed for general connected objects. The borders of 4-connected objects are determined in \cite{RosenfeldKak1982} as the 8-borders since the 4-borders are considered as ``thick". Using the same idea, \cite{VossSuesseBuchBV} presents a time optimized algorithm that avoids repeated neighbour examinations. 
The ``Contour tracing algorithm" for 8-connected objects by Pavlidis from \cite{PavlidisBook1982} first prioritizes ``looking at the 4-neighbours" but in fact examines the 8-neighbours (with some repetitions) of each last found border pixel in counterclockwise order until detecting the next one. So, it essentially also coincides with our Algorithm \ref{alg:bound-tracing-for-z(p)}, except that \cite{PavlidisBook1982} uses the simplified ending condition. 
  
Some authors first propose methods to find a sequence of pairs of 4-neighbours $(p,q)$, called edges or cracks, $p$ belonging to the object and $q$ to the background, and later consider the corresponding points $p$ to form a sequence of border pixels, see for example \cite{RosenfeldKak1982,Rosenfeld1970Connectivity,Kong2001DigTop}. The ``Algorithm for flat flies" from \cite{HermanBook} (p. 6) is a simplified and intuitive formulation of such classical edge-following methods, which involves a boundary concept that is distinct from the definitions in our present paper.

As known from works as \cite{RosenfeldKak1982,Rosenfeld1970Connectivity,RosenfeldBook79,Rosenfeld1973ArcCurve,Rosenfeld1974Adjacency}, the 
usage of a $k$-adjacency for the set of object pixels and an $l$-adjacency for the background, where $(k,l)\in\{ (4,8), (8,4)\}$, avoids topological paradoxes, such mixed adjacency is the actual standard for square pixels \cite{KletRosDigGeometry2004,GonzalezWoods4,GonzalezBookMatlab3,KletteConcise2014}. This is justified by the Separation Theorem due to Rosenfeld from \cite{Rosenfeld1970Connectivity,RosenfeldBook79,Rosenfeld1973ArcCurve} which states that for $(k,l) \in\{ (4,8), (8,4)\}$, if $C$ is a simple $k$-path (also called digital Jordan $k$-curve) in $\mathbb{Z}^2$ having at least four pixels, then $C$ separates $\mathbb{Z}^2$ in exactly two $l$-components $X$ and $Y$ (i.e.,  $(\mathbb{Z}^2\setminus C)$ is the union of its $l$-components $X$ and $Y$), and any $p\in C$ is $l$-adjacent to at least one pixel in $X$ and to one in $Y$. Nevertheless, border meshes are not guaranteed to be simple paths; they pass through tiles more than once when returning from an end tile or when passing thin object parts.

It is important to note that Algorithm \ref{alg:bound-tracing-for-z(p)} works on the whole tiling only with the $k$-adjacency, $k\in\{ 4,8\}$, since it acts on object tiles, it inspects all $k$-neighbours of $t_0$ and of each $t_n$ including their $k$-neighbours lying in the background. After having obtained all border meshes, the other $l$-adjacency may be considered for the background to study properties of the objects and their holes.

Now let us apply Algorithm \ref{alg:bound-tracing-for-z(p)} on the 8-adjacency graph $G$ on $\mathcal{T}$ equipped with the counterclockwise or clockwise orientation $Z$, and an $8$-connected object $\mathcal{C}\subset\mathcal{T}$. The search for the starting pair $(t,q)$ with $t\in \mathcal{C}$, $q\not\in \mathcal{C}$ is performed by scanning the rows of $\mathcal{T}$ from the left to the right. If $t$ is the first found object tile and $q$ its left 4-neigbour then $q$ belongs to the infinite component $\mathcal{D}$ of $(\mathcal{T}\setminus\mathcal{C})$, the resulting border mesh \textit{Cont} circumscribes the whole object. The latter is ensured by Theorem \ref{thm:Alg-finds-contour} if $\mathcal{C}$ has an edge-connected background; analogous properties for more general objects may be studied in future work. If a repeated application of Algorithm \ref{alg:bound-tracing-for-z(p)} finds $q$ belonging to some $4$-hole of $\mathcal{C}$ and $t$ as its 4-neighbour in the same row of $\mathcal{T}$ then \textit{Cont} circumscribes exactly this $4$-hole, which corresponds to the common practice of border tracing for square pixels described in modern textbooks as \cite{GonzalezWoods4,GonzalezBookMatlab3}.

\begin{figure}
\centering
\includegraphics[height=3.5cm]{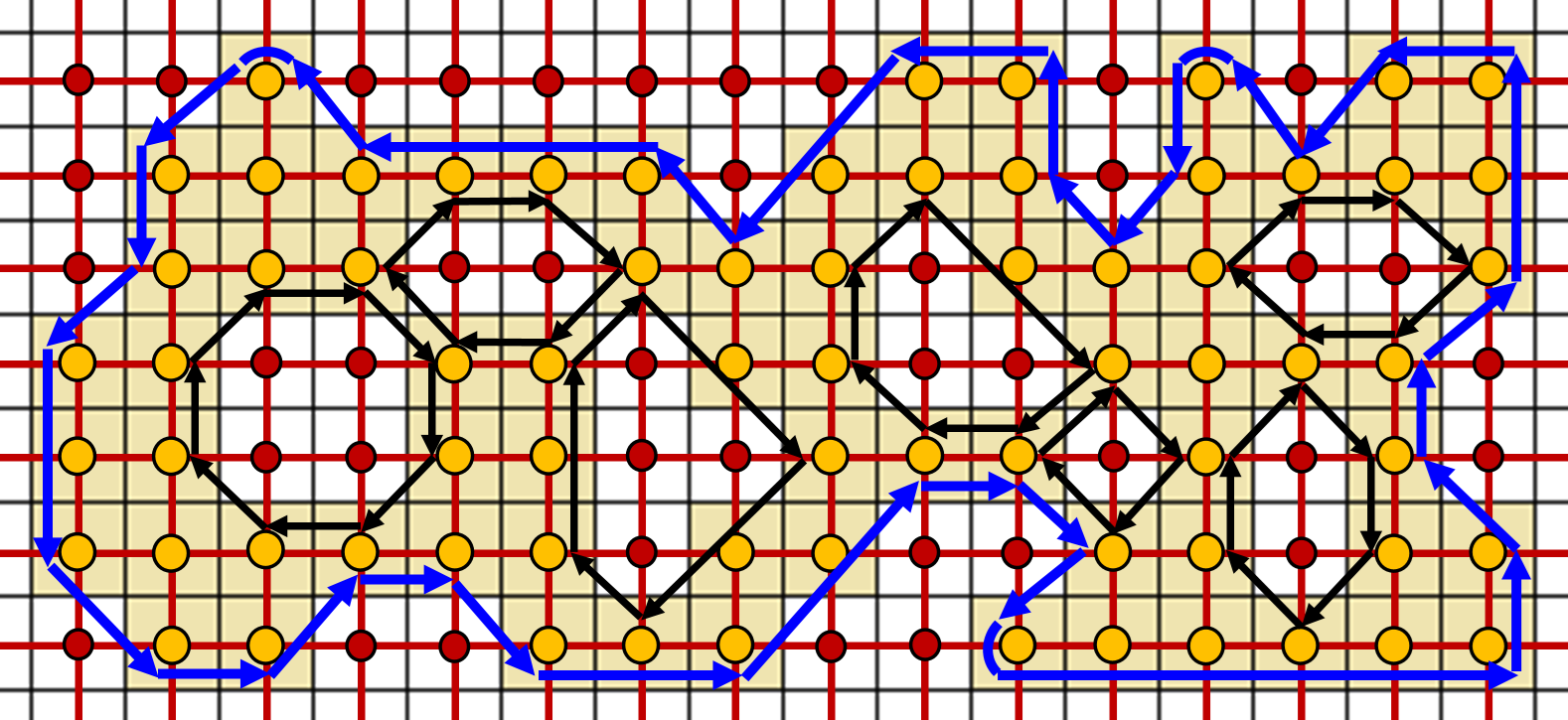}
\hskip0.1cm
\includegraphics[height=3.5cm]{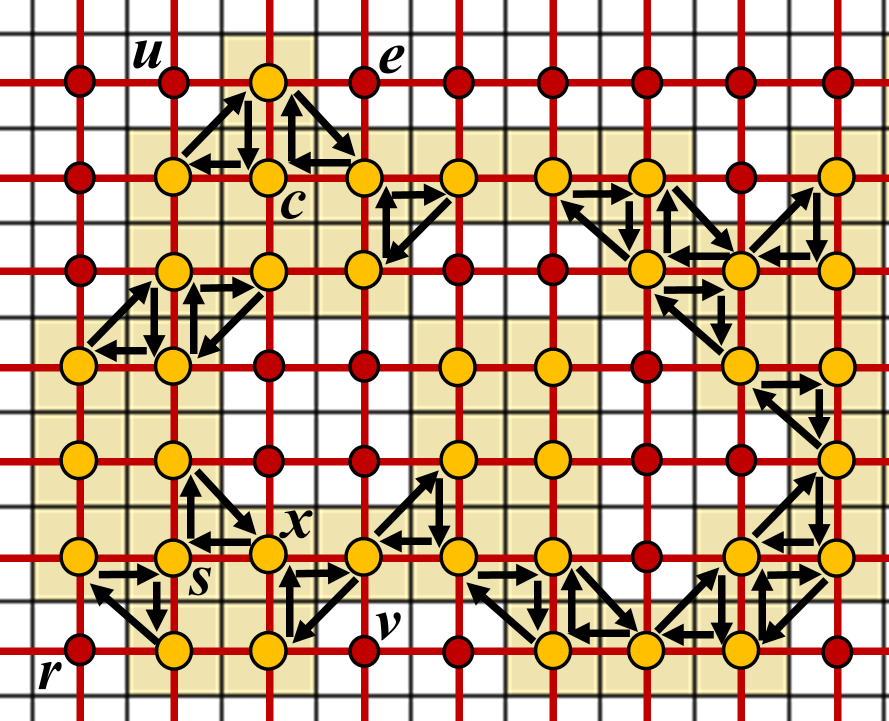}
\caption{Left figure: contour and border meshes circumscribing holes of the object from Figure \ref{fig:Ex5-obj-4complement} under the 8-adjacency. The right figure shows a part of the object, which contains a lot of other border meshes depicted by black arrows. For better visibility, the diagonal graph edges are not drawn.}
\label{fig:Ex5-obj-8Border-8otherBorder}
\end{figure}

As examples, for the 4-connected object with its 4-contour in Figure \ref{fig:Ex5-obj-4Border-6Border} (left part), considering the background with the 8-adjacency, there is a bijection between the holes and the border meshes distinct from the contour; the same is true for the 8-connected object in Figure \ref{fig:Ex5-obj-8Border-8otherBorder} when the background is treated with the 4-adjacency. 
Since a 4-connected object also is 8-connected, Algorithm \ref{alg:bound-tracing-for-z(p)} can determine its 4-contour \textit{Cont}$_4$ working with $k=4$ and its 8-contour \textit{Cont}$_8$ using $k=8$, generally \textit{Cont}$_4\neq $\textit{Cont}$_8$.

\begin{figure}
\centering
\includegraphics[height=2.8cm]{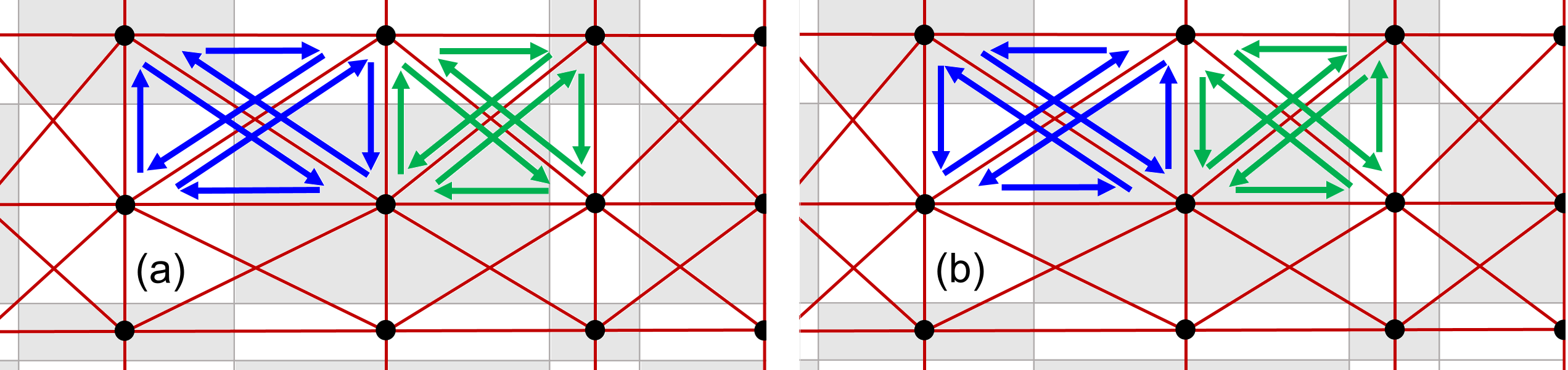}
\caption{Meshes generated by the counterclockwise (a) and clockwise (b) orientations on the 8-adjacency graph of a rectangular tiling. The tiles are alternately shaded, the graph edges are drawn in brown.}
\label{fig:8-adjacency-atomic-meshes}
\end{figure}

The right part of Figure \ref{fig:Ex5-obj-8Border-8otherBorder} shows a lot of border meshes of length 3 inside the object that do not circumscribe holes. These are remaining parts of the meshes generated by the counterclockwise or clockwise orientation on the 8-adjacency graph $G$ of any rectangular tiling, see Figure \ref{fig:8-adjacency-atomic-meshes}. All meshes of $G$ have that form and length 8. Each mesh involves a group of four nodes, the union of the corresponding tiles form a rectangle. When exactly one tile is missing from such a group in the object, a small triangular border mesh is generated. If exactly two tiles are missing from such a group in the object, regardless whether these are 4- or 8-neighbours, they participate in a border mesh that circumscribes the whole object or some hole. So, border meshes distinct from these latter types only can be of length 3 and as those shown in Figure \ref{fig:Ex5-obj-8Border-8otherBorder}.

These border meshes of length 3, which are not of interest for describing the border or the holes of an object with more than three tiles, are not detected by Algorithm \ref{alg:bound-tracing-for-z(p)} when searching for a starting pair $(t,q)$ via scanning the tiling rows one by one. They can be found using special starting pairs $(t,q)$ that are 8-neighbours, for example, taking the notations in Figure \ref{fig:Ex5-obj-8Border-8otherBorder}, with $(t,q)\in \{ (c,u), (c,e), (s,r), (x,v)\} $, i.e., with $q$ being the missing object tile in a group of four tiles forming a rectangle, and $t$ being the tile diagonally opposite to $q$.

\section{Border tracing in triangular tilings including non-\-pla\-nar adja\-cency graphs}
\label{sect:contour-triangular-non-planar}

Now let $\mathcal{T}$ be a triangular tiling with a $k$-adjacency. Assume that the $k$-adjacency graph $G_k$ is embedded in $\mathbb{R}^2$ representing each tile by its centre point and each graph edge by a straight line segment joining neighbours and oriented by the counterclockwise or clockwise orientation $Z$. 

\begin{figure}
\centering
\includegraphics[height=2.8cm]{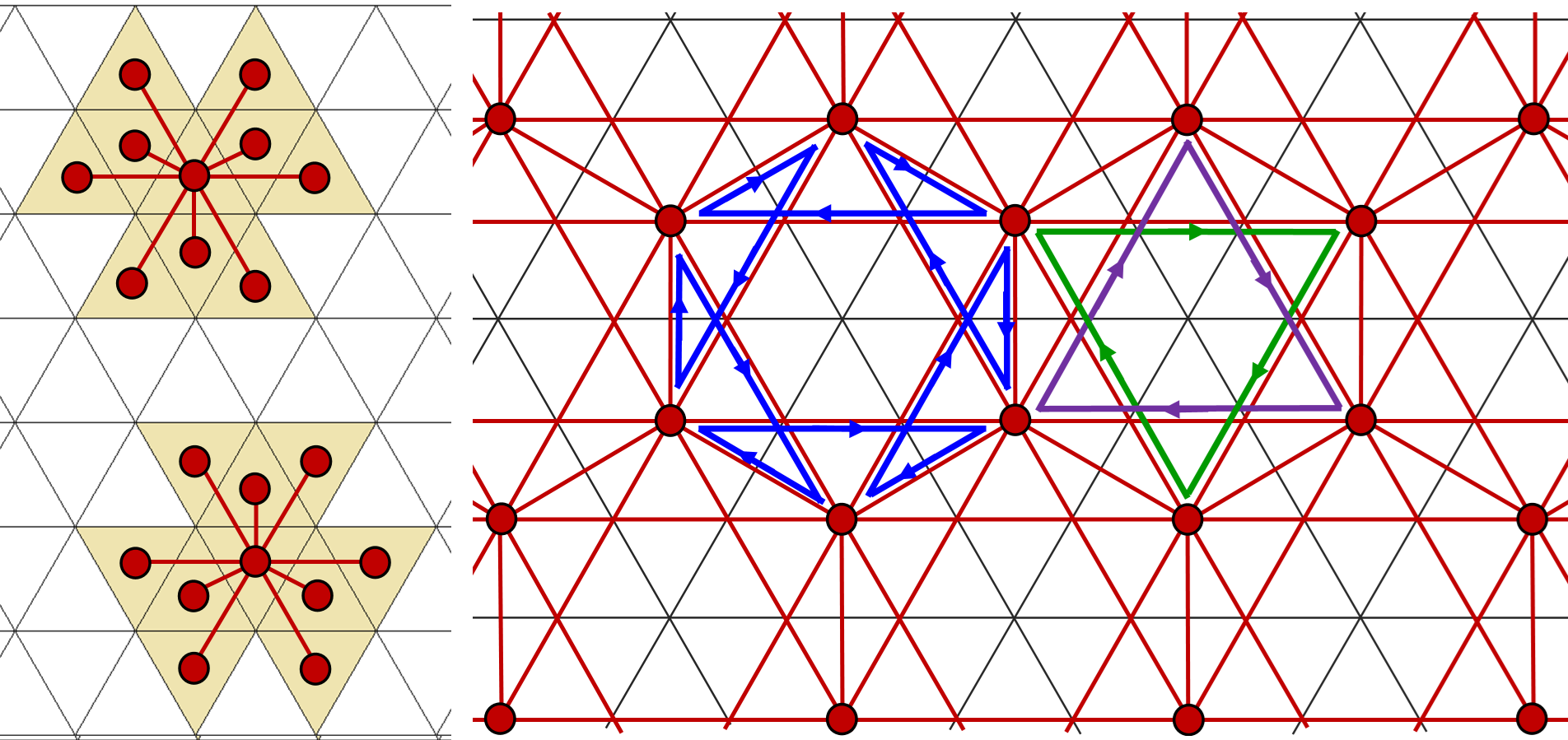}
\includegraphics[height=2.8cm]{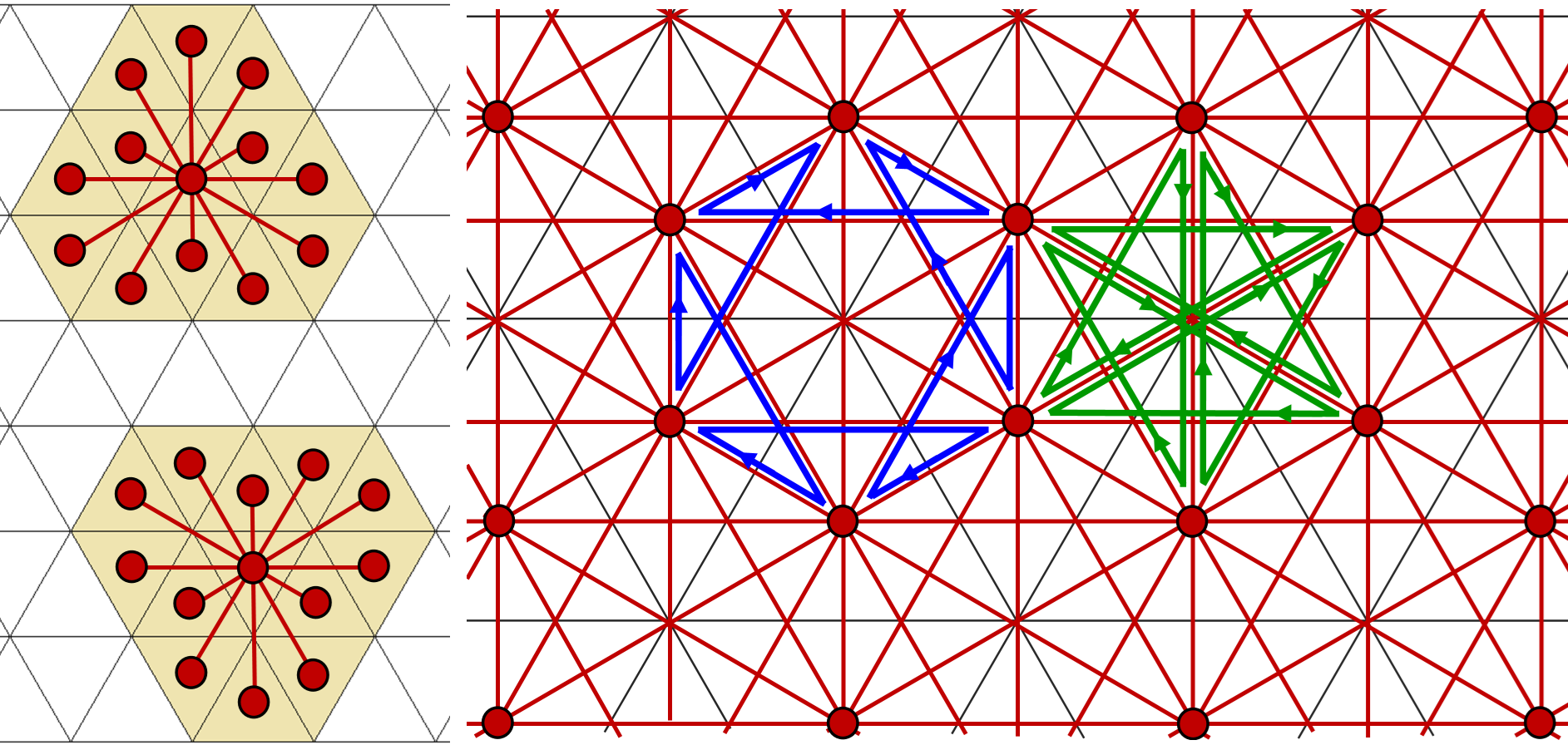}
\caption{In the standard triangular tiling with the $k$-adjacency for $k=9$ and $k=12$, the counterclockwise orientation generates three types of meshes with lengths 12 and 3 in $G_9$, and two types of meshes of length 12 in the vertex-adjacency graph $G_{12}$, depicted in blue, green and purple colours. The graph edges are drawn as brown lines, whereas thin black lines mark the triangles of the tiling.}
\label{fig:triang-9N-12N-meshes}
\end{figure}

\begin{figure}
\centering
\includegraphics[height=2.9cm]{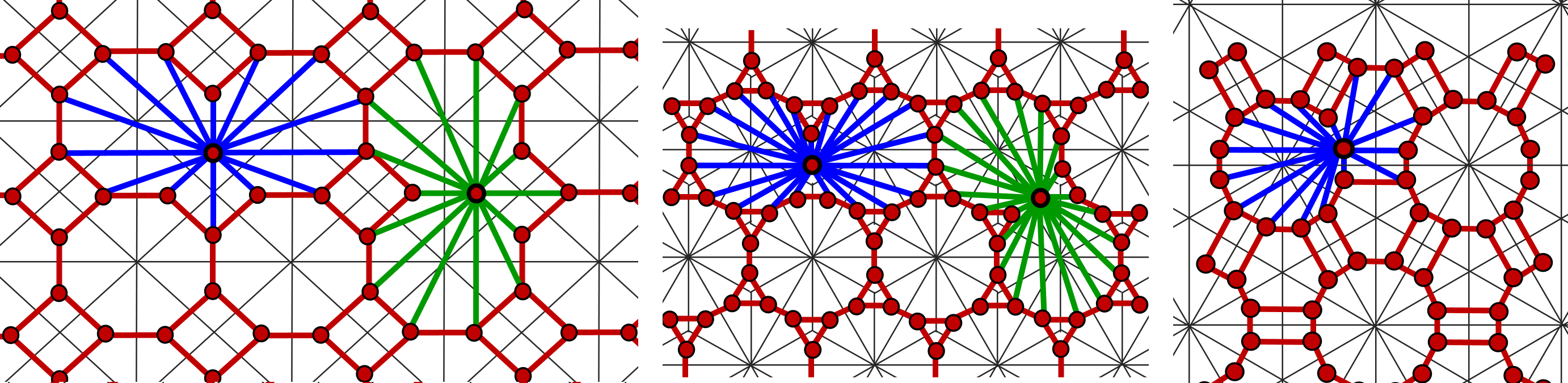}
\caption{For the tilings from Figure \ref{fig:polyg-adjac-graphs-3}, the vertex-neighbours of selected tiles are shown via the graph edges drawn in blue and green, additionally inserted into the edge-adjacency graph depicted by brown dots and lines. The number of vertex-neighbours of every tile now is 14, 21 and 16, respectively.}
\label{fig:triang-special-vertex-neighbours}
\end{figure}

\begin{figure}
\centering
\includegraphics[height=3.3cm]{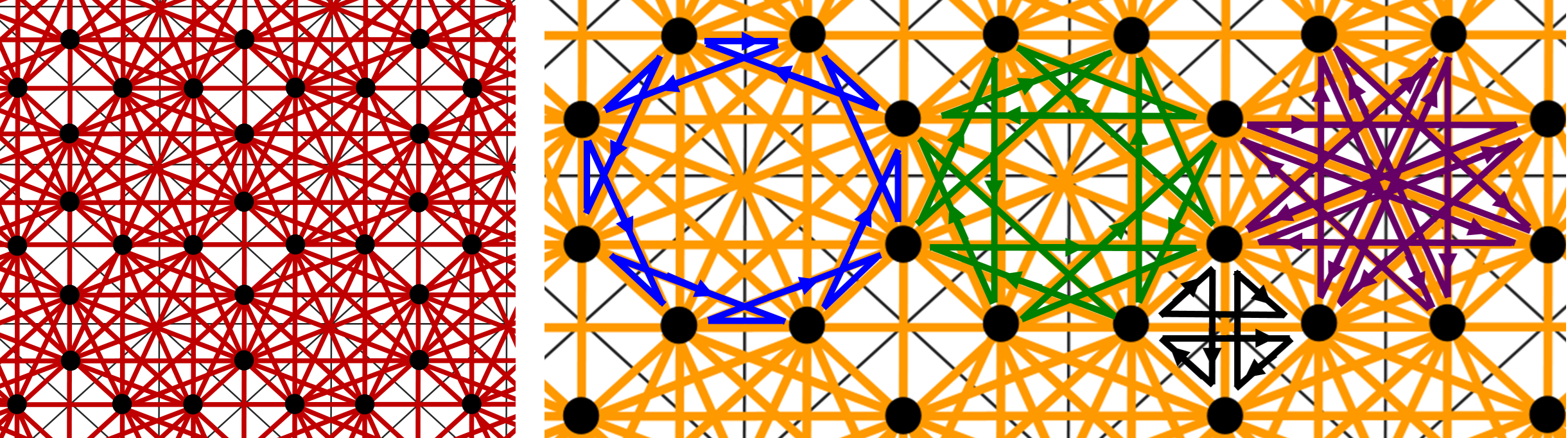}
\caption{The nodes of the vertex-adjacency graph of a tiling from Figure \ref{fig:triang-special-vertex-neighbours} are drawn as black dots, the graph edges as brown or orange straight lines. Each tile has 14 neighbours, the counterclockwise orientation generates four types of meshes of lengths 8, 12 and 16, shown in distinct colours in the right picture.}
\label{fig:triang-special-vertex-meshes}
\end{figure}

The edge-adjacency is a 3-adjacency and generates a planar graph as those treated in Section \ref{sect:contour-planar-adj-graph}. For a triangular tiling where every tile vertex is the vertex of exactly six tiles, now let $k\in \{ 3,9,12\}$, $k=12$ gives the vertex-adjacency, and   tiles $t, t'$ are called \textbf{\textit{9-neighbours}} if they are edge-neighbours or have a common edge-neighbour. Both the 9- and 12-adjacencies were considered as interesting, for example, in \cite{Nagy2017_Morphology,Nagy2020,Nagy2014,Nagy2023}. For other types of triangular tilings, consider the vertex-adjacency. Then the set of $k$-neighbours of any tile includes all its edge-neighbours. Figures \ref{fig:polyg-adjac-graphs-2}(a)(b)(d) and \ref{fig:polyg-adjac-graphs-3} show graphs $G_3$, Figure \ref{fig:polyg-adjac-graphs-2}(e) a graph $G_{12}$, and Figure \ref{fig:Freeman-3-12-triangular} the Freeman codes for the 3-and 12-adjacencies on the standard triangular tiling, Figure \ref{fig:triang-9N-12N-meshes} presents examples of adjacency graphs $G_9$ and $G_{12}$ with the meshes provided by the counterclockwise orientation, other examples are exposed in Figure \ref{fig:triang-special-vertex-neighbours} and a vertex-adjacency graph with its meshes in Figure \ref{fig:triang-special-vertex-meshes}. 

Let us apply Algorithm \ref{alg:bound-tracing-for-z(p)} on $G_k$ and a $k$-connected object $\mathcal{C}\subset\mathcal{T}$ that is surrounded by background tiles. Appropriate scanning, beginning with background tiles until finding a first object tile $t_0\in \mathcal{C}$ with a neighbour $q\not\in \mathcal{C}$, provides a starting pair $(t_0,q)$ such that $q$ belongs to the infinite component of $(\mathcal{T}\setminus\mathcal{C})$. Algorithm \ref{alg:bound-tracing-for-z(p)} uses $t_0$ and $q$ to determine $t_1$ and then a border mesh \textit{Cont} $=(t_0, t_1, t_2, \cdots , t_n)$, which is expected to circumscribe the whole object. The latter is guaranteed by Theorem \ref{thm:Alg-finds-contour} if $\mathcal{C}$ has an edge-connected background and $t_0, q$ are edge-neighbours; further research could generalize this for weaker assumptions. 

\begin{figure}
\centering
\includegraphics[height=2.9cm]{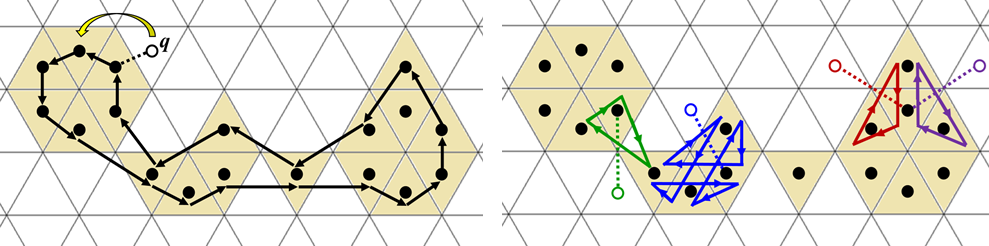}
\caption{The left figure shows a vertex-connected object in the standard triangular tiling with its contour illustrated by black arrows, the starting pair $(t_0,q)$ of edge-neighbours for Algorithm \ref{alg:bound-tracing-for-z(p)} is indicated by a dotted black line. The right figure presents some other border meshes in diverse colours; for each one, the starting pair of vertex-neighbours is shown by a dotted line.}
\label{fig:triang-klein-BspA}
\end{figure}

The object $\mathcal{C}$ in the vertex-adjacency graph of the standard triangular tiling in Figure \ref{fig:triang-klein-BspA} satisfies the conditions of Theorem \ref{thm:Alg-finds-contour}, hence Algorithm \ref{alg:bound-tracing-for-z(p)} determines its contour starting with any pair of edge-neighbours $(t_0,q)$, $t_0\in\mathcal{C}$, $q\not\in\mathcal{C}$. The importance of this latter assumption is illustrated in the figure showing some other border meshes which can be obtained by Algorithm \ref{alg:bound-tracing-for-z(p)} starting with certain pairs of vertex-neighbours. These border meshes are generated from the meshes from Figure \ref{fig:triang-9N-12N-meshes} that occur in each group of six triangles forming a regular hexagon in the whole adjacency graph, by the restriction of the orientation to the object.

For 3- or 12-connected objects without holes in the standard triangular tiling, boun\-da\-ry tracing was treated in \cite{Wiederhold_LNCS2024,Wiederhold_DAM2024}. But Algorithm \ref{alg:bound-tracing-for-z(p)} may also find the border meshes that circumscribe holes of $\mathcal{C}$, starting with appropriate neighbours $(t,q)$, $t\in \mathcal{C}$ and $q$ belonging to a hole. For example, the border mesh that circumscribes the edge-connected object $\mathcal{C}$ in Figure \ref{fig:Two-examples-orient-borders} is obtained by any starting pair of edge-neighbours $(t,q)$, $t\in \mathcal{C}$ and $q$ from the infinite complementary component, while taking $q$ from one of the two edge-holes lead to the border mesh that goes around the two holes together. The relation between these border meshes and the holes may be non-bijective when only one adjacency is used. The experience of the mixed 4- and 8-adjacencies on rectangular tilings suggests to consider a pair of distinct adjacencies for the object and the background for triangular tilings, which could be studied in the context of topological separation properties.  

\begin{figure}
\centering
\includegraphics[height=3cm]{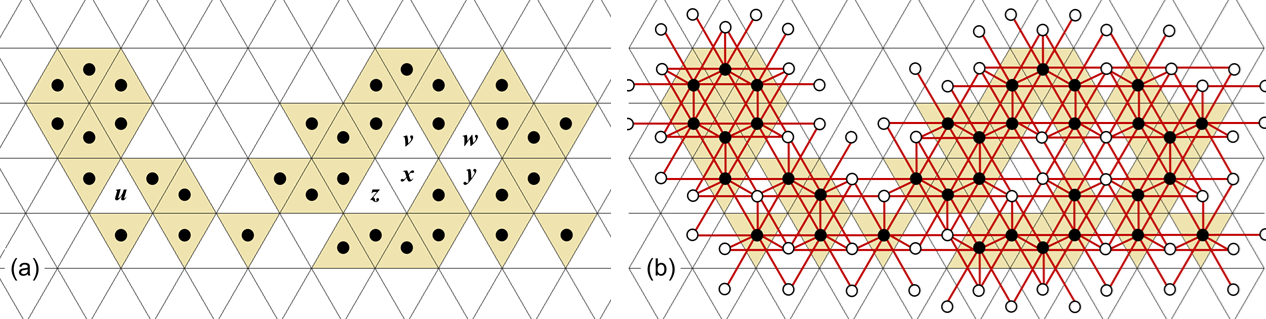}
\vskip0.1cm
\includegraphics[height=2.6cm]{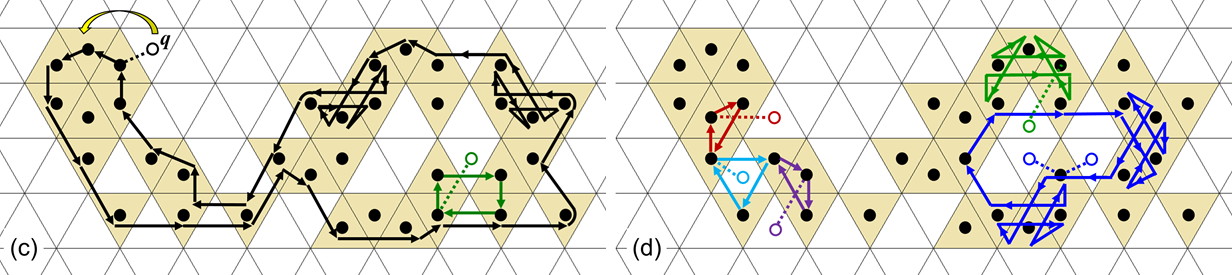}
\caption{The 9-connected object in the standard triangular tiling shown in (a) has a hole formed by the tiles $v, w, x, y, z$, the tile $u$ is not a hole since there are 9-paths from $u$ to the infinite complementary component. In (b), for the 9-adjacency graph, only the edges  between object tiles and from some object tile to the background are drawn. The border mesh depicted in black in (c) circumscribes the object, it is obtained for the counterclockwise orientation by Algorithm \ref{alg:bound-tracing-for-z(p)}, starting, for example, with the two tiles connected by the dotted black line. The border mesh illustrated in blue colour in (d) goes around the hole, two starting pairs of tiles are indicated by dotted blue lines. In similar form, some other border meshes are drawn in other colours in (c) and (d), these are generated by the restriction of the adjacency and the orientation to the object, from the meshes from Figure \ref{fig:triang-9N-12N-meshes} that occur repeatedly in the whole graph.}
\label{fig:triang-klein-BspB}
\end{figure}

The last example illustrates that for general adjacencies and connected objects which do not satisfy the conditions of Theorem \ref{thm:Alg-finds-contour}, it is far from trivial to obtain border meshes that circumscribe ``in a nice way" the object or the holes. The object in Figure \ref{fig:triang-klein-BspB} is connected and has one hole, in the 9-adjacency graph of the standard triangular tiling. The figure shows some border meshes obtained by Algorithm \ref{alg:bound-tracing-for-z(p)} starting with certain vertex-neighbours. These meshes are remaining parts of the meshes present in the whole graph in each group of six tiles forming a regular hexagon, hence the selection of the starting tiles is important. The example makes visible that such remaining parts even may belong to the meshes that circumscribe the object or the holes, which makes it difficult to define a contour similar to Definition \ref{def:contour-found-by-Alg} and to study their relation to the boundary due to Definition \ref{def:boundary-Sklansky}.

\section{Conclusion and Future Work}
\label{sec:conclusion}

This article proposes a Border Mesh Tracing Algorithm to determine border meshes and contours for digital objects which are sets of polygonal tiles. What border meshes or contours exactly are, depend on an adjacency relation $A$ defined on the polygonal tiling $\mathcal{T}$, and on an orientation imposed on the graph $(\mathcal{T}, A)$. The boundary of an object $\mathcal{C}$ considered in this paper is a set of object tiles, a border mesh of $\mathcal{C}$ is a closed path in $(\mathcal{T}, A)$ of boundary tiles, and a contour of $\mathcal{C}$ is a special type of border mesh. 

Detailed attention is given to the usage of our algorithm and to study the border meshes for connected objects without holes, under the edge- and vertex-adjacencies. Numerous examples are considered in hexagonal, rectangular and triangular tilings, including non-planar adjacency graphs. Our work can be employed, for example, to find and analyse boundaries of digital objects made from rectangular, triangular or hexagonal pixels. 

Future work includes the implementation of the Border Mesh Tracing Algorithm for objects in triangular and hexagonal tilings, using several adjacency relations, and the investigation about potential applications of these contours to analyse digital images or other types of objects made from tiles. Future research may aim to weaken the assumptions of Theorem \ref{thm:Alg-finds-contour} and to define and study contours for objects with holes. The latter is related to topological separation properties of border meshes, which are not guaranteed to be digital Jordan curves.



\bibliographystyle{splncs04}
\bibliography{Biblio_BoundPolygTiling_2025}

\appendix
\section*{Appendix --- Proof of Theorem \ref{thm:Alg-finds-contour}}

\begin{proof}
Since $(\mathcal{T}\setminus \mathcal{C})$ is edge-connected, $\gamma = fr(|\mathcal{C}|)$ is a closed weakly simple poly\-go\-nal curve that encloses $|\mathcal{C}|$ and touches itself only in a finite number of points, it is a Jordan curve if $A$ is the edge-adjacency. Since $|\mathcal{C}|$ is a union of (at least two) simple polygons, $\gamma$ is a concatenation of (at least four) polygon sides of certain object tiles: $\gamma = s_1\cup s_2\cup s_3\cup \cdots \cup s_m$. There is a unique manner to counterclockwise trace the curve $\gamma$ such that the object lies on the left of each side $s_i$ and the background on the right, and another unique way to clockwise trace $\gamma$ such that the object lies on the right of each $s_i$ and the background on the left. The curve $\gamma$ does not pass through some $s_i$ twice because all tiles are simple polygons and hence two-dimensional.

Using the hypotheses, suppose that $s_1$ is the common side of the edge-neighbours $t_0,q$ with $t_0\in \mathcal{C}$ and $q\not\in \mathcal{C}$, which are used in Step 1 of Algorithm \ref{alg:bound-tracing-for-z(p)} to generate the border mesh \textit{Cont} $=(t_0, t_1, t_2, \cdots , t_n)$.

Assume first that $Z = \{ z(t): t\in\mathcal{T}\}$ is the counterclockwise orientation for $G$, and that the ordered cyclic sequence $S= (s_1, s_2, s_3, \cdots , s_m)$ of sides of object tiles represents the counterclockwise tracing of $\gamma $, i.e., $|\mathcal{C}|$ always lies on the left of $\gamma$ and $(\mathbb{R}^2\setminus |\mathcal{C}|)$ on the right. Denote the endpoints of $s_1$ by $a_1, a_2$ such that the polygon $t_0$ lies on the left of $\overrightarrow{a_1a_2}$ and $q$ on the right. The point $a_2$ also is an endpoint of $s_2$, then denote the other endpoint of $s_2$ by $a_3$, and continue such denotations until $a_m = a_1$, to obtain the point sequence $(a_1, a_2, a_3, \cdots , a_m)$ which also describes the counterclockwise tracing of $\gamma$, see Figure \ref{fig:TheoremProof}.

\smallskip\noindent (1) First let $A$ be the vertex-adjacency. 
Since edge-neighbours also are $A$-neighbours, Algorithm \ref{alg:bound-tracing-for-z(p)} can locate $q$ in $z(t_0)$, and then examines the $A$-neighbours of $t_0$ in counterclockwise order, beginning with the successor of $q$ in $z(t_0)$, until detecting $t_1$ as the first object tile. The border mesh \textit{Cont} is uniquely determined by the ordered pair $(t_0,t_1)$. The tile $t_1$ shares the vertex $a_2$ with $t_0$, or, more sides $s_2, s_3, \cdots , s_t$ of the polygon $t_0$ are subsequent in counterclockwise tracing the Jordan curve $fr(|t_0|)$ (as happening in Figure \ref{fig:TheoremProof}(a) with $t=3$) until $s_{t+1}$ is not a side of $t_0$ and then $t_1$ shares the vertex $a_{t+1}$ with $t_0$. Summarizing, $s_1, s_2, s_3, \cdots , s_t$ ($t\geq 1$) are sides of $t_0$ being subsequent in $S$ and in tracing the curve $fr(|t_0|)$, but $s_{t+1}$ is not a side of $t_0$ and $t_1$ shares $a_{t+1}$ with $t_0$. In particular, from all tiles in $z(t_0)$ after $q$ and sharing $a_{t+1}$ with $t_0$, $t_1$ is the first object tile, this implies that $s_{t+1}$ is a side of $t_1$.
Defining $F_0= \overrightarrow{a_1a_2}\cup \overrightarrow{a_2a_3}\cup \overrightarrow{a_3a_4}\cup \cdots \cup \overrightarrow{a_ta_{t+1}}$ ($t\geq 1$), both $F_0$ and $F_0\cup \overrightarrow{a_{t+1}a_{t+2}}$ result as curves that are parts of $\gamma$. 

Algorithm \ref{alg:bound-tracing-for-z(p)} finds $t_2$ as the first object tile when inspecting all vertex-neighbours of $t_1$ in counterclockwise order, starting with the successor of $t_0$ in $z(t_1)$. By similar arguments as before, then there are sides $s_{t+1}, s_{t+2}, s_{t+3}, \cdots , s_{t+j}$ with $j\geq 1$ of $t_1$ that are subsequent in $S$ and in tracing the curve $fr(|t_1|)$, but $s_{t+j+1}$ is not a side of $t_1$, $t_2$ shares $a_{t+j+1}$ with $t_1$, and hence $s_{t+j+1}$ is a side of $t_2$. Define $F_1= \overrightarrow{a_{t+1}a_{t+2}}\cup \overrightarrow{a_{t+2}a_{t+3}}\cup \cdots \cup \overrightarrow{a_{t+j}a_{t+j+1}}$, then both $F_1$ and $F_1\cup \overrightarrow{a_{t+j+1}a_{t+j+2}}$ are curves belonging to $\gamma$.

In general, Algorithm \ref{alg:bound-tracing-for-z(p)} obtains from each $t_k$ the next tile $t_{k+1}$, which permits to define for $k= 1,2,3, \cdots , n,n+1$ the curve $F_k = \overrightarrow{a_{i}a_{i+1}}\cup \overrightarrow{a_{i+1}a_{i+2}}\cup \overrightarrow{a_{i+2}a_{i+3}}\cup \cdots \cup \overrightarrow{a_{j}a_{j+1}}$ ($1\leq i\leq j$) of sides of $t_k$ that are subsequent in (the cyclic sequence) $S$ and in counterclockwise tracing the curve $fr(|t_k|)$, and such that $s_{j+1}$ is a side of $F_{k+1}$. In particular, each $F_k$ contains at least one side of the polygon $t_k$. As result, both $F_k$ and $F_k\cup \overrightarrow{a_{j+1}a_{j+2}}$ are curves being parts of $\gamma$.

When Algorithm \ref{alg:bound-tracing-for-z(p)} stops after determining $t_{n+1}= t_0$ and $t_{n+2}= t_1$, $F_{n+1}$ is defined as a union of directed sides of $t_{n+1} = t_0$ being subsequent in $S$ and in counterclockwise tracing the curve $fr(|t_0|)$, and such that the next side in $S$ is a side of $t_1$. Finally, we have to update $F_0:= F_{n+1}$, because $F_0$ originally defined above eventually is a proper subset of $F_{n+1}$ since the neighbour $q$ of $t_0$ used to start Algorithm \ref{alg:bound-tracing-for-z(p)} may be not the (immediate) successor of $t_n$ in $z(t_{n+1})$. After this updating, the desired representation $\gamma =  F_0 \cup F_1 \cup \cdots \cup F_n$ is obtained, i.e., the border mesh \textit{Cont} circumscribes the object.  

\smallskip\noindent (2) Now let $A$ be the edge-adjacency, and \textit{Cont} $=(t_0, t_1, t_2, \cdots , t_n)$ the border mesh determined by Algorithm \ref{alg:bound-tracing-for-z(p)}, which uses the sequences $z(t_k)$ of the counterclockwise ordered edge-neighbours of $t_k$, $k\in\{ 0, 1, 2, \cdots , n\}$. Then \textit{Cont} contains the border mesh $V=(v_0, v_1, v_2, \cdots , v_w)$ obtained by Algorithm \ref{alg:bound-tracing-for-z(p)} for the vertex-adjacency as a subsequence, with $t_0= v_0$, $n\geq w$. While \textit{Cont} is an edge-path, $V$ is a vertex-path. For example, in Figure \ref{fig:TheoremProof}(b), $v_1=t_4, v_2= t_6, v_3= t_7, v_4= t_8, v_5= t_{12}$.  

\noindent (2a) If $V$ results as an edge-path then $V=$ \textit{Cont}, the representation constructed in (1) serves to declare the proof as done. Otherwise, \textit{Cont} can be obtained by completing the cyclic sequence $V$, substituting each pair of tiles $v_k, v_{k+1}$ that are not edge-neighbours, by an edge-path that connects $v_k$ and $v_{k+1}$ and is found by Algorithm \ref{alg:bound-tracing-for-z(p)} as a part of \textit{Cont}. In the sequel we will construct the desired representation $\gamma =  F_0 \cup F_1 \cup \cdots \cup F_n$ of \textit{Cont} out of that of $V$. 

For this, denote the representation obtained in (1) for $V$ by $\gamma =  H_0 \cup H_1 \cup \cdots \cup H_w$, where for each $k= 0,1,2, \cdots , w$, the curve $H_k = \overrightarrow{a_{i}a_{i+1}}\cup \overrightarrow{a_{i+1}a_{i+2}}\cup \cdots \cup \overrightarrow{a_{j}a_{j+1}}$ (with $1\leq i< j$) of sides of $v_k$ that are subsequent in (the cyclic sequence) $S$ and in counterclockwise tracing of $fr(|v_k|)$ is such that $\overrightarrow{a_{i-1}a_{i}}$ is a side of $v_{k-1}$ belonging to $H_{k-1}$, and $\overrightarrow{a_{j+1}a_{j+2}}$ is a side of $v_{k+1}$ belonging to $H_{k+1}$. As $v_0= t_0$, define $F_0= H_0$.

\noindent (2b) Now let $v_k$ be any tile of $V$. Denote by $z_{vertex}(v_k)$ the cyclic sequence of all vertex-neighbours of $v_k$ in counterclockwise order, it contains $v_{k-1}$ and $v_{k+1}$, hence $z_{vertex}(v_k) = (v_{k-1},q_1, q_2,\cdots , q_y, v_{k+1}, r_1, r_2,\cdots , r_l)$ with $y,l\geq 0$. For example, in Figure \ref{fig:TheoremProof}(b), $v_4=t_8$, $y=4$, $v_5= t_{12}$, $l=6$ in $z_{vertex}(v_4)$. By the performance of Algorithm \ref{alg:bound-tracing-for-z(p)}, all (eventually existing) tiles $q_1, q_2,\cdots , q_y$ belong to the background.

The tile $v_k$ also belongs to \textit{Cont}: $v_k= t_x$ for some $x\in\{ 0,1,\cdots ,n\}$. If $v_{k}$ and $v_{k+1}$ are edge-neighbours, then $v_{k+1}= t_{x+1}$, in this case define $F_{x+1}= H_{k+1}$. 

Now suppose that $v_{k}$ and $v_{k+1}$ are not edge-neighbours, then $v_{k+1}$ is not the successor of $v_{k} = t_x$ in \textit{Cont}, $v_{k}$ and $v_{k+1}$ have the common vertex $a_{j+1}$. Since $v_{k}$ and $v_{k+1}$ do not share a side, $y\geq 1$ in $z_{vertex}(v_k)$. Because $q_1, q_2,\cdots , q_y$ are not object tiles, and $t_{x+1}$ is the first object tile in $z(t_x)$ after $t_{x-1}$, $t_{x+1}= r_i$ for some $i\in\{ 1,2,\cdots , l\}$. As $\overrightarrow{a_{j}a_{j+1}}$ is the last side of $v_k$ in $H_k$ (i.e., the last side in counterclockwise tracing $fr(|v_k|)$ which belongs to $\gamma $), the next side of $v_k$ is common to $v_k = t_x$ and $t_{x+1} = r_i$. This implies that all tiles $v_{k+1}, r_1, r_2,\cdots , r_i, v_k$ have the common vertex $a_{j+1}$. Since these tiles constitute all elements from $v_{k+1}$ up to $r_i$ in $z_{vertex}(v_k)$, all pairs $(v_{k+1}, r_1)$, $(r_1, r_2)$, $(r_2, r_3)$, $\cdots $, $(r_{i-1}, r_i)$, $(r_i, v_k)$ are edge-neighbours. Then Algorithm \ref{alg:bound-tracing-for-z(p)} finds the sequence $(t_x, t_{x+1}, t_{x+2}, \cdots , t_{x+i}, t_{x+i+1})$ with $t_x= v_k$, $t_{x+1} = r_i$, $t_{x+2} = r_{i-1}$, $t_{x+3} = r_{i-2}$, $\cdots $, $t_{x+i} = r_1$, $t_{x+i+1} = v_{k+1}$, as a part of \textit{Cont}. Defining $F_{x+1} =  F_{x+2} = F_{x+3} = \cdots = F_{x+i} = \{ a_{j+1}\}$ and $F_{x+i+1}= H_{k+1}$, we obtain the curve $F_{x+1} \cup F_{x+2} \cup F_{x+3} \cup \cdots \cup F_{x+i} \cup H_{k+1} =  \{ a_{j+1}\}\cup H_{k+1} = H_{k+1}$ belonging to $\gamma$.

\noindent (2c) Starting with $F_0= H_0$, let the sets $F_1, F_2, F_3, \cdots F_n, F_{n+1}$ be generated applying the construction scheme of (2b). At the end, as in part (1), we update the set $F_0$ as $F_0= F_{n+1}$. By the construction, the resulting cyclic sequence $(F_0, F_1, F_2, F_3, \cdots F_n)$ satisfies the affirmations of the theorem. 

\smallskip\noindent (3) The proof for the clockwise orientation of $G$ would be analogous, starting by supposing that $\gamma = fr(|\mathcal{C}|) = s_1\cup s_2\cup s_3\cup \cdots \cup s_m$, also represented by the point sequence $(a_1, a_2, a_3, \cdots , a_m)$, corresponds to the clockwise curve tracing, i.e., such that $|\mathcal{C}|$ always lies on the right of $\gamma$ and $(\mathbb{R}^2\setminus |\mathcal{C}|)$ on the left. For this, the endpoint denotation of the sides $ s_1, s_2, ,\cdots , s_m$ begins such that $t_0$ lies on the right of $\overrightarrow{a_1a_2}$ and $q$ on the left. The construction of the sets $F_0, F_1, \cdots , F_n$ and arguments analogous as those from above lead to obtain the desired representation $\gamma =  F_0 \cup F_1 \cup \cdots \cup F_n$. 
\end{proof}

\end{document}